\documentclass[11pt,a4paper]{article}

\usepackage[T1]{fontenc}
\usepackage{lmodern}
\usepackage{authblk}

\usepackage[a4paper,margin=2cm]{geometry}

\usepackage{amsmath,amsthm,amsfonts,amssymb}

\usepackage{graphicx}
\usepackage{tikz}
\usetikzlibrary{shapes.geometric}
\usepackage{lscape}
\usepackage{rotating}
\usepackage{rotfloat}

\usepackage{multirow}
\usepackage{booktabs}
\usepackage{threeparttable}

\usepackage{framed}
\usepackage{xcolor}

\usepackage[round]{natbib}
\usepackage[colorlinks=true,allcolors=blue]{hyperref}

\graphicspath{{Fig/}}

\usepackage{bm}
\newtheorem{theorem}{Theorem}
\usepackage[doublespacing]{setspace}
\usepackage[fontsize=12pt]{fontsize}

\newcommand{\cN}{\mathcal{N}}   

\newcommand{\bb}{{\bf b}}

\newcommand{\cI}{\mathcal{I}}

 \newcommand{\balpha}{\ensuremath{\boldsymbol{\alpha}}}  
 \newcommand{\bbeta}{\ensuremath{\boldsymbol{\beta}}}

  \newcommand{\bx}{\ensuremath{\mathbf{x}}}

\newcommand{\R}{\ensuremath{\mathbb{R}}}

\newcommand{\E}{\ensuremath{\mathbb{E}}} 
 
\newcommand{\N}{\ensuremath{\mathbb{N}}}

\title{\large\bfseries
A Covariate-Driven Branching Process Model 
with Sibling Dependence}

\author[1]{Nancy L. Garcia}
\author[1]{Alex Rodrigo dos S. Sousa\thanks{
Corresponding author: asousa@unicamp.br}}
\author[2]{Luz Marina Gomez}
\author[3]{Pablo M. Rodriguez}

\affil[1]{Department of Statistics,
Universidade Estadual de Campinas (UNICAMP), Brazil}

\affil[2]{Department of Statistics,
Universidade Federal de Pernambuco (UFPE), Brazil}

\affil[3]{Department of Public Health,
Universidade Federal do Maranh\~ao (UFMA), Brazil}

\date{}

\begin{document}

\maketitle

\begin{abstract}
Traditional branching processes often rely on the assumption of sibling independence, ignoring critical familial correlations driven by shared genetic and environmental influences. To address this limitation, we introduce a novel branching process model that simultaneously incorporates individual covariates and accounts for dependency among siblings. We evaluate the model's statistical performance using synthetic simulations and apply it to two empirical datasets, family data on high blood pressure and the publicly available Minnbreast dataset. The results demonstrate that modeling sibling dependence significantly alters outcome projections for high blood pressure and breast cancer. By integrating key covariates such as age and genetic factors, our model achieves superior predictive accuracy and provides more precise estimates of familial risk. This adaptable framework offers significant utility for complex epidemiological and biological research.\\


\end{abstract}

\section{Introduction}

Branching process models have long served as powerful mathematical tools for understanding the propagation of events over time, finding extensive utility in biological and epidemiological research. 
The Galton–Watson branching process is one of the classical stochastic models for population growth, where individuals reproduce independently according to a common offspring distribution, see \cite{guttorp1991statistical} for a comprehensive overview of branching processes and statistical inference for these models. Extensions of this framework have incorporated environmental and individual covariates into the reproduction mechanism, allowing the birth rate or offspring distribution to vary as a function of observed characteristics. Such covariate-dependent branching processes are particularly useful in biological, epidemiological, and ecological applications, where reproduction may depend on age, genetic traits, environmental conditions, or spatial effects, see for example, \cite{farrington2003branching}, \cite{held2005statistical}, and \cite{paul2008multivariate}. However, traditional branching models frequently rely on a critical, yet often unrealistic, assumption: the independence of siblings or offspring within a given generation. While mathematically convenient, this assumption fails to account for the complex familial correlations arising from shared genetic backgrounds and environmental exposures, which are vital components in the study of hereditary and chronic conditions. Recently \cite{gallagher2022branching} introduced a new branching model that allowed some correlation among individuals in the same cluster in order to identify risk factors and tracking dynamics, such as in the context of infectious disease transmission. However, further investigation in this direction is needed, motivating the developments presented in this work.

We propose a novel branching process model for familial data that explicitly incorporates patient-level covariates while accounting for sibling dependence. Built within a Generalized Linear Mixed Model (GLMM) framework, this approach integrates individual predictors, such as age and known genetic factors, to improve predictive accuracy and yield more precise familial risk estimates. Sibling dependence is accounted for through random effects, assumed to follow either normal or Poisson distributions. The choice between normal and Poisson random effects depends on the nature of the unobserved heterogeneity. Normal random effects are suitable for representing continuous and symmetric latent variability, allowing both positive and negative deviations from the population-level effect. In contrast, Poisson random effects provide an alternative for modeling discrete and right-skewed latent heterogeneity, particularly when unobserved factors are associated with count-based mechanisms. Considering both distributions allows us to accommodate different structures of dependence among individuals within the same family and to assess the robustness of the proposed methodology under different distributional assumptions. We prove that the resulting estimators are consistent under both distributions as the number of families increases while individual family sizes remain finite with probability one which is the primary regime of interest when modeling human familial diseases. Notably, for normal random effects, consistency is also established when family sizes grow. Furthermore, we consider two modeling frameworks: the unitype model, in which only individuals exhibiting the characteristic of interest are considered, and the multitype model, in which individuals are classified into different categories according to their characteristics.

We first evaluate the model's performance through comprehensive synthetic simulations before applying it to two real-world epidemiological datasets: familial hypertension data and the Minnbreast breast cancer study. Our findings demonstrate that formally modeling sibling dependence substantially alters risk assessments for complex conditions such as hypertension and breast cancer, capturing nuances entirely missed under standard independence assumptions. Ultimately, the flexibility and robustness of this framework establish it as a versatile tool for a wide range of biological and epidemiological applications.

The remainder of this paper is organized as follows. Section 2 introduces the unitype model with random effects following normal or Poisson distributions, along with the estimation procedures and asymptotic properties of the estimators. Section 3 presents the multitype model and its corresponding estimation procedures. Section 4 reports simulation studies designed to evaluate the performance of the proposed estimators. Section 5 presents two applications to real datasets, and Section 6 concludes the paper with final remarks.

\section{Models and estimation procedure for unitype branching process}

Consider $N(0)$ independent individuals in generation 0. Regardless of generation, each individual is associated with a $p$-dimensional vector of covariates (e.g., sex, age, or genetic markers) that may influence its reproduction rate.

\begin{figure}[htb]
\begin{tikzpicture}[
  grow=down,
  level distance=2.5cm,
  level 1/.style={sibling distance=3.8cm},
  level 2/.style={sibling distance=2.0cm},
  level 3/.style={sibling distance=1.7cm},
  every node/.style={
    draw,
    ellipse,
    inner sep=4pt,
    font=\small
  },
  edge from parent/.style={draw, thin}
]

\node {$0\mathbf{1}1$}
  child { node {$1\mathbf{1}1$}
    child { node {$2\mathbf{11}1$} }
    child { node {$2\mathbf{11}2$}
      child { node {$3\mathbf{112}1$} }
    }
  }
  child { node {$1\mathbf{1}2$}
    child { node {$2\mathbf{12}1$}
      child { node {$3\mathbf{121}1$} }
      child { node {$3\mathbf{121}2$} }
    }
  }
  child { node {$1\mathbf{1}3$} }
  child { node {$1\mathbf{1}4$}
    child { node {$2\mathbf{14}1$} }
    child { node {$2\mathbf{14}2$} }
    child { node {$2\mathbf{14}3$} }
  };

\end{tikzpicture}
\caption{Family tree for the $\ell$th progenitor with $Z_{0\mathbf{1}1}^{(\ell)}=4$, $Z_{1\mathbf{1}1}^{(\ell)}=2$, $Z_{1\mathbf{1}2}^{(\ell)}=1$, $Z_{1\mathbf{1}3}^{(\ell)}=0$, $Z_{1\mathbf{1}4}^{(\ell)}=3$, $Z_{2\mathbf{11}1}^{(\ell)}=0$,  $Z_{2\mathbf{11}2}^{(\ell)}=1$, $Z_{2\mathbf{12}1}^{(\ell)}=2, Z_{2\mathbf{14}1}^{(\ell)}= Z_{2\mathbf{14}2}^{(\ell)}=Z_{2\mathbf{14}3}^{(\ell)}=Z_{3\mathbf{112}1}^{(\ell)} = Z_{3\mathbf{121}1}^{(\ell)} = Z_{3\mathbf{121}2}^{(\ell)} =  0$.} \label{fig:1}
\end{figure}
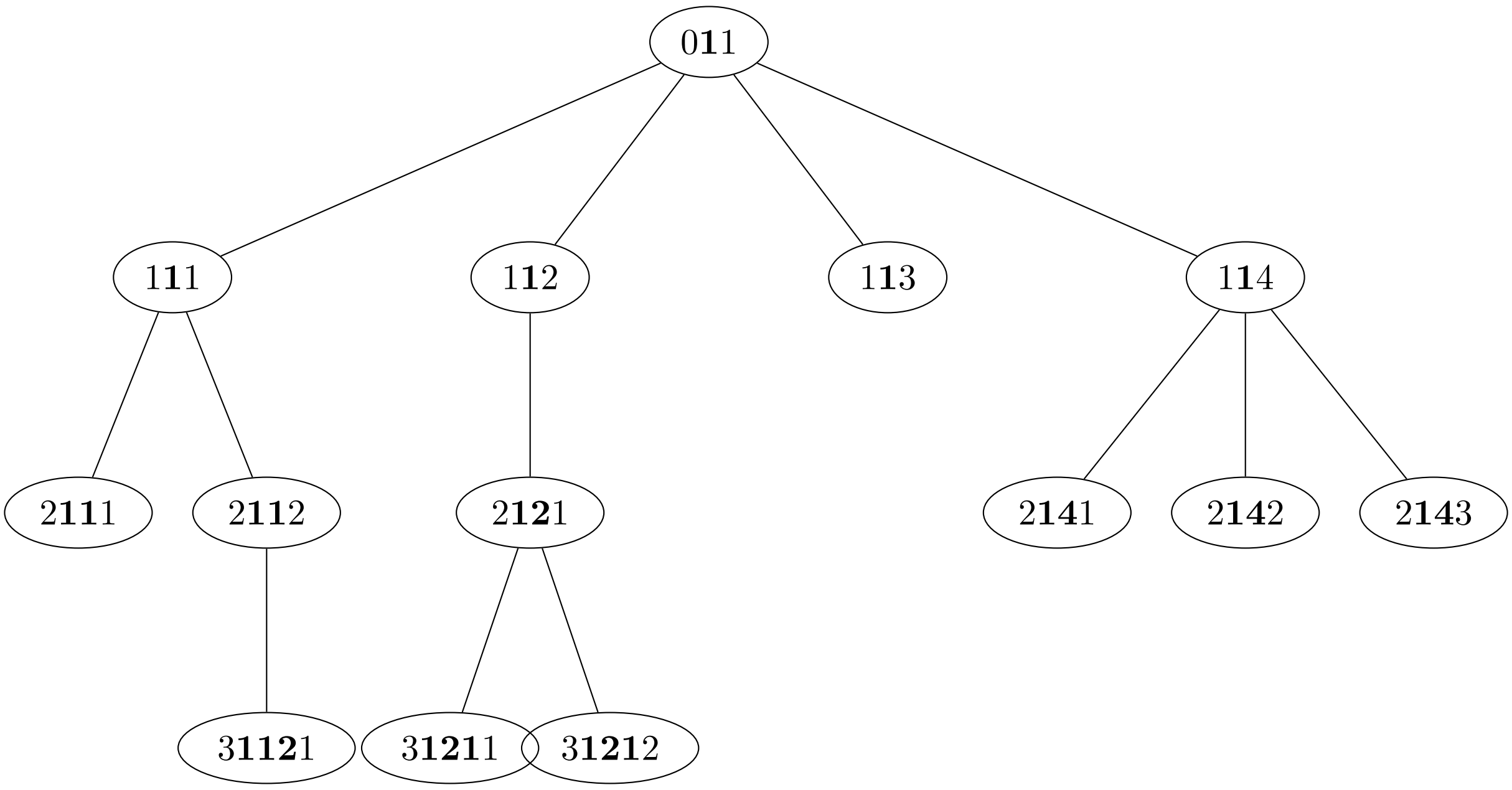

{\bf Notation:} The superscript $(\ell)$ denotes the $\ell$-th family, which is founded by a single individual in generation 0. Let $\cI = \cup_{n \ge 1} \N^{n}$ be the set of finite sequences of positive integers. All variables and vectors are indexed by the subscript $g \bb i$, where $g \in \N$, $\bb \in \cI$, and $i \in \N$ represent the generation, parenthood, and individual index within the family, respectively (see Figure~\ref{fig:1}).

Although we assume that distinct families evolve independently, we allow for dependence among members within the same family. For each family $\ell = 1, \ldots, N(0)$ and individual $g \bb i$, let $\boldsymbol{x}^{(\ell)}_{g \bb i}$ denote the covariate vector of dimensions $p$ and $Z^{(\ell)}_{g \bb i}$ represent the size of its progeny. Figure \ref{fig:1} illustrates this hierarchical branching structure across generations, highlighting the individual-level  offspring counts within a single family tree. We will assume that
$$ Z^{(\ell)}_{0\mathbf{1}1} \sim \mbox{Poisson}(\lambda_{0 \mathbf{1} 1}^{(\ell)})$$ 
are independent random variables with  $\lambda_{0 \mathbf{1} 1}^{(\ell)} = \exp(\alpha + \boldsymbol{\beta}' \boldsymbol{x}_{0 \mathbf{1} 1}^{(\ell)})$. 
We index these children as $\cI_{0 \mathbf{1} 1}^{(\ell)} = \{1\mathbf{1}1,1\mathbf{1}2, \ldots, 1\mathbf{1}Z^{(\ell)}_{0\mathbf{1}1}\}$. 

For subsequent generations $g \ge 2$, for each progeny $\cI_{(g-1) \bb i}$, define its next generation as 
$$\mathcal{I}_{g \bb i}^{(\ell)} = \{g \bb\mathbf{i} s, s=1, \ldots, Z^{(\ell)}_{g \bb i}\},$$
and 
$$\mathcal{I}_{g}^{(\ell)} = \cup_{(\bb,i)}\mathcal{I}_{g \bb i}^{(\ell)}.$$

This process continues until the observed $M^{(\ell)}$-th generation.

\vspace{1cm}

\subsection{Independent case} \label{sec:ind1}
For the sake of completeness, and to fix notation, in this subsection we consider the siblings to procriate independently. 
 For $g \ge 1$, $\ell =1, \ldots, N(0)$, $g \bb i \in \mathcal{I}_{g}^{(\ell)}$, let 
$$Z^{(\ell)}_{g \bb i} \sim \mbox{Poisson}(\lambda_{g \bb i}^{(\ell)})$$
be independent distributed random variables denoting the number of children of the $g \bb i$-th element of the generation $g$ of the family $\ell$, where 
\begin{equation}
    \lambda_{g \bb i}^{(\ell)} = \exp(\alpha + \boldsymbol{\beta}' \boldsymbol{x}^{(\ell)}_{g \bb i}),
\end{equation}
$\alpha \in \mathbb{R}$ and $\boldsymbol{\beta} = (\beta_1,\ldots,\beta_p)' \in \mathbb{R}^p$. The dataset is then composed by $\boldsymbol{z}=\left\{Z^{(\ell)}_{g \bb i}; \, {g \bb i} \in \mathcal{I}_{g}^{(\ell)}, \mbox{ for } g=0, \ldots, M^{(\ell)}\right\}$.
Assuming that every generation is independent, the likelihood function $L(\alpha, \boldsymbol{\beta} | \boldsymbol{z})$ and the corresponding log-likelihood function $\ell(\alpha, \boldsymbol{\beta} | \boldsymbol{z})$ can be written respectively as
\[
L(\alpha, \boldsymbol{\beta} | \boldsymbol{z}) = \prod_{l=1}^{N(0)} \prod_{g=0}^{M^{(\ell)}-1} \prod_{(\bb, i): g \bb i \in I^{(\ell)}_g} \exp(-\lambda^{(\ell)}_{g \bb i}) \frac{(\lambda^{(\ell)}_{g \bb i})^{Z^{(\ell)}_{g \bb i}}}{Z^{(\ell)}_{g \bb i}!},
\]
\[
\ell(\alpha, \boldsymbol{\beta} | \boldsymbol{z}) \propto \sum_{l=1}^{N(0)} \sum_{g=0}^{M^{(\ell)}-1} \sum_{(\bb, i): g \bb i \in I^{(\ell)}_g} \left( -\exp(\alpha + \boldsymbol{\beta}' \boldsymbol{x}^{(\ell)}_{g \bb i}) + Z^{(\ell)}_{g \bb i} (\alpha + \boldsymbol{\beta}' \boldsymbol{x}^{(\ell)}_{g \bb i}) \right).
\]

Assuming we have just one covariate, the maximum likelihood estimators of $\alpha$ and $\beta$ are given by solving the normal equations:
\[
\frac{\partial}{\partial \alpha} \ell(\alpha, \beta | z) = \sum_{l=1}^{N(0)} \sum_{g=0}^{M^{(\ell)}-1} \sum_{(\bb, i): g \bb i \in I^{(\ell)}_g} \left( -\exp(\alpha + \beta x^{(\ell)}_{g \bb i}) + Z^{(\ell)}_{g \bb i} \right) = 0,
\]
and
\[
\frac{\partial}{\partial \beta} \ell(\alpha, \beta | z) = \sum_{l=1}^{N(0)} \sum_{g=0}^{M^{(\ell)}-1} \sum_{(\bb, i): g \bb i \in I^{(\ell)}_g} \left( -x^{(\ell)}_{g \bb i} \exp(\alpha + \beta x^{(\ell)}_{g \bb i}) + Z^{(\ell)}_{g \bb i} x^{(\ell)}_{g \bb i} \right) = 0.
\]

The case with multiple covariates yields analogous normal equations.

\subsection{Normal random effect}

The assumption of independence among siblings is not adequate for many real life applications. For example, if we study high blood pressure, it has a genetic component that is shared among siblings. In this case, in order to introduce a positive correlation among siblings, we can use the usual GLM incorporating a normal random effect model, see for example \cite{mcculloch2008generalized}.




For $g \geq 1$, $\ell = 1, \dots, N(0)$, $g \bb i \in I^{(\ell)}_g$, let $\eta^{(\ell)}_{g\bb} \sim \mathrm{N}(0, \sigma^2)$, $\sigma >0$, be iid normal random variables and let
\begin{equation} \label{number_pois}
Z^{(\ell)}_{g \bb i} \sim \text{Poisson}(\lambda^{(\ell)}_{g \bb i}),
\end{equation}
be random variables denoting the number of offspring of the $g \bb i$-th element of generation $g$ of the family $\ell$ with mean $\lambda^{(\ell)}_{g \bb i}$ given by 
\begin{equation} \label{mean_pois}
\lambda^{(\ell)}_{g \bb i} = \exp\{\alpha + \bm{\beta'} \bm{x}^{(\ell)}_{g \bb i}  + \eta^{(\ell)}_{g\bb}\}.
\end{equation}
Thus, the mean number of offspring for each individual depends on both its covariates and a normal random effect shared among its siblings.



Let $\bm{\theta} = (\alpha,\beta_1,\ldots, \beta_p,\sigma)'$ be the vector of $p+2$ parameters, $\bm{z}$ be the vector of observations and $\bm{\eta}$ be the vector of random effects. The complete likelihood function is given by
\begin{eqnarray*}
L\big(\bm{\theta}\mid \bm{z}, \bm{\eta}\big)
& = & \prod_{\ell,g,(\bb, i)} \frac{1}{\sigma\sqrt{2\pi}}  \exp\!\left\{-\,\frac{(\eta_{g\bb}^{(\ell)})^{2}}{2\sigma^{2}}\right\} \times \\
&& \quad \quad \times  
\frac{\exp\!\big\{-\exp\{\alpha + \bm{\beta}' \bm{x}_{g \bb i}^{(\ell)} + \eta_{g\bb}^{(\ell)}\}\big\}
\left[\exp\{\alpha + \bm{\beta}' \bm{x}_{g \bb i}^{(\ell)} + \eta_{g\bb}^{(\ell)}\}\right]^{\,z_{g \bb i}^{(\ell)}}}{z_{g \bb i}^{(\ell)}!}, 
\end{eqnarray*}

and the corresponding complete log-likelihood function is 
\begin{align*}
\ell\big(\bm{\theta} \mid \bm{z}, \bm{\eta}\big) &= \log(L\big(\bm{\theta} \mid \bm{z}, \bm{\eta} \big)) = \\[4pt]
&= -n\log(\sigma \sqrt{2\pi}) +  \sum_{\ell,g,(\bb, i)} \{[-\exp\{\alpha + \bm{\beta}' \bm{x}_{g \bb i}^{(\ell)} + \eta_{g\bb}^{(\ell)}\} - \frac{(\eta_{g\bb}^{(\ell)})^{2}}{2\sigma^{2}} ] + \\ 
&+ z_{g \bb i}^{(\ell)}(\alpha + \bm{\beta}' \bm{x}_{g \bb i}^{(\ell)} + \eta_{g\bb}^{(\ell)}) - \log(z_{g \bb i}^{(\ell)}!)
\}.
\end{align*}

\subsubsection{EM estimation}

In the independent case, the parameters are estimated by maximum likelihood through the corresponding normal equations. In the present setting, however, the presence of unobserved random effects requires parameter estimation via the Expectation-Maximization (EM) algorithm, see \cite{em_dempster}.

To perform the E-step of the EM algorithm at iteration $t$, we need to calculate the expected value of the complete log-likelihood function with respect to the conditional distribution of $\bm{\eta} \mid \bm{z}, \bm{\theta}^{(t)}$, i.e,
\begin{equation}\label{e_step}
    Q(\bm{\theta} \mid \bm{\theta}^{(t)}) = \mathbb{E}_{\bm{\eta} \mid \bm{z}, \bm{\theta}^{(t)}}[l\big(\bm{\theta}\mid \bm{z}, \bm{\eta} \big)]. 
\end{equation}
thus, for the normal random effect case, we have that
\begin{align} \label{q_norm}
Q(\bm{\theta} \mid \bm{\theta}^{(t)}) 
&= -n\log(\sigma \sqrt{2\pi}) +  \sum_{\ell,g,(\bb, i)} \{[-\mathbb{E}_{\bm{\eta}\mid\bm{z},\bm{\theta}^{(t)}}[\exp\{\alpha + \bm{\beta}' \bm{x}_{g \bb i}^{(\ell)} + \eta_{g\bb}^{(\ell)}\}] -  \nonumber\\
&-\frac{\mathbb{E}_{\bm{\eta} \mid \bm{z},\bm{\theta}^{(t)}}[(\eta_{g\bb}^{(\ell)})^{2}]}{2\sigma^{2}} ] + z_{g \bb i}^{(\ell)}(\alpha + \bm{\beta}' \bm{x}_{g \bb i}^{(\ell)} + \mathbb{E}_{\bm{\eta} \mid \bm{z},\bm{\theta}^{(t)}}[\eta_{g\bb}^{(\ell)}]) - \log(z_{g \bb i}^{(\ell)}!)
\}  . 
\end{align}

Next, we must compute the expectations in \eqref{q_norm} with respect to the conditional distribution of $\bm{\eta} \mid \bm{z}, \bm{\theta}^{(t)}$, which does not admit a closed form. However, since
\begin{eqnarray*}
\lefteqn{p(\eta_{g\bb}^{(\ell)} \mid z_{g \bb i}^{(\ell)},\bm{\theta}^{(t)}) \propto p(z_{g \bb i}^{(\ell)} \mid \eta_{g\bb}^{(\ell)},\bm{\theta}^{(t)}) p(\eta_{g\bb}^{(\ell)} \mid \bm{\theta}^{(t)}) = }\\
&=& \frac{\exp\!\big\{-\exp\{\alpha^{(t)} + (\bm{\beta}')^{(t)}\bm{x}_{g \bb i}^{(\ell)} + \eta_{g\bb}^{(\ell)}\}\big\}
\left[\exp\{\alpha^{(t)} + (\bm{\beta}')^{(t)} \bm{x}_{g \bb i}^{(\ell)} + \eta_{g\bb}^{(\ell)}\}\right]^{\,z_{g \bb i}^{(\ell)}}}{z_{g \bb i}^{(\ell)}!} \ \\[4pt]
&& \quad \times \frac{1}{\sigma^{(t)}\sqrt{2\pi}}    \exp\!\left\{-\,\frac{(\eta_{g\bb}^{(\ell)})^{2}}{2(\sigma^{(t)})^{2}}\right\},
\end{eqnarray*}

Since the conditional posterior distribution of the random
effect does not have a closed-form expression, we employ
a Monte Carlo (MC) approach based on the Metropolis--Hastings
algorithm to approximate the required conditional expectations
\citep{RobertCasella2004}.

For each random effect $\eta_{g\bb}^{(\ell)}$, the
sampling procedure consists of the following steps:

\begin{enumerate}

\item \textbf{Initialization.}
Set an initial value $\eta_{g\bb}^{(\ell,0)}$
and choose a proposal variance $s_\eta^2>0$.

\item \textbf{Proposal generation.}
At iteration $m$, generate a candidate from a
Gaussian random-walk proposal:
\[
\eta_{g\bb}^{(\ell,*)}
\sim N\left(
\eta_{g\bb}^{(\ell,m-1)},s_\eta^2
\right).
\]

\item \textbf{Acceptance probability.}
Compute the Metropolis--Hastings acceptance
probability
\[
a_m =
\min\left\{
1,
\frac{
p(\eta_{g\bb}^{(\ell,*)}
\mid z_{g\bb i}^{(\ell)},\bm{\theta}^{(t)})
}{
p(\eta_{g\bb}^{(\ell,m-1)}
\mid z_{g\bb i}^{(\ell)},\bm{\theta}^{(t)})
}
\right\}.
\]

Since the proposal distribution is symmetric,
the proposal densities cancel in the ratio.

\item \textbf{Acceptance or rejection.}
Generate $U_m\sim U(0,1)$ and set
\[
\eta_{g\bb}^{(\ell,m)}
=
\begin{cases}
\eta_{g\bb}^{(\ell,*)},
& \text{if } U_m\leq a_m,\\
\eta_{g\bb}^{(\ell,m-1)},
& \text{otherwise}.
\end{cases}
\]

\item \textbf{Monte Carlo approximation.}
After discarding the first $B$ iterations as
burn-in, retain $M$ samples
\[
\eta_{g\bb}^{(\ell,B+1)},\ldots,
\eta_{g\bb}^{(\ell,B+M)}.
\]

For any integrable function $h$, approximate
the conditional expectation by
\[
\mathbb{E}\left[
h(\eta_{g\bb}^{(\ell)})
\mid z_{g\bb i}^{(\ell)},\bm{\theta}^{(t)}
\right]
\approx
\frac{1}{M}
\sum_{m=B+1}^{B+M}
h\left(\eta_{g\bb}^{(\ell,m)}\right).
\]

\end{enumerate}

These Monte Carlo approximations are subsequently
used in the E-step of the MCEM algorithm to update
the model parameters in the M-step.

Finally, the M-step is the maximization of $Q(\bm{\theta} \mid \bm{\theta}^{(t)})$, i.e, 
\begin{equation}\label{m_step}
    \bm{\theta}^{(t+1)} = \arg_{\bm{\theta}} \max Q(\bm{\theta}\mid \bm{\theta}^{(t)}).
\end{equation}

\subsubsection{Asymptotic Properties under Gaussian Random Effects}

For each founder family $\ell = 1, \ldots, N(0)$, generation $g$ and lineage $\bb$, let $\eta^{(\ell)}_{g\bb} \stackrel{\mathrm{i.i.d.}}{\sim} \mathcal{N}(0, 1)$, and assume that, conditioned on $\eta^{(\ell)}_{g\bb}$ and the covariates, the offspring counts $Z^{(\ell)}_{g\mathbf{b}i}$ are conditionally independent with
\begin{equation}\label{eq:gaussian_glmm}
Z^{(\ell)}_{g\mathbf{b}i} \mid \eta^{(\ell)}_{g\bb}, \boldsymbol{x}^{(\ell)}_{g\mathbf{b}i} \sim \mathrm{Poisson}\!\left(\lambda^{(\ell)}_{g\mathbf{b}i}\right), \qquad \log \lambda^{(\ell)}_{g\mathbf{b}i} = \alpha + \boldsymbol{\beta}'\boldsymbol{x}^{(\ell)}_{g\mathbf{b}i} + \sigma \eta^{(\ell)}_{g\bb},
\end{equation}
where $\boldsymbol{\theta} = (\alpha, \boldsymbol{\beta}', \sigma)' \in \Theta \subset \mathbb{R}^{p+1} \times (0, \infty)$ denotes the unknown parameter vector.



Conditioned on the realized branching tree structure and covariates $\bm{x}^{(\ell)}$, the sibships $\boldsymbol{Z}^{(\ell)}_{g\mathbf{b}} = (Z^{(\ell)}_{g\mathbf{b}i})_{i \in \mathcal{I}^{(\ell)}_{g\mathbf{b}}}$ are conditionally independent across distinct parents $(g, \mathbf{b})$ and we have 

\begin{align} \label{exp_fam1}
p(z_{g \bb i}^{(\ell)}) &= \frac{e^{-\lambda_{g \bb i}^{(\ell)}} (\lambda_{g \bb i}^{(\ell)})^{z_{g \bb i}^{(\ell)}}}{z_{g \bb i}^{(\ell)}!} \mathbb{I}_{\{0,1,\ldots\}}(z_{g \bb i}^{(\ell)})  \nonumber \\
&= \exp\{z_{g \bb i}^{(\ell)} \log(\lambda_{g \bb i}^{(\ell)}) - \exp\{\log(\lambda_{g \bb i}^{(\ell)})\} - \log(z_{g \bb i}^{(\ell)}!)\}\mathbb{I}_{\{0,1,\ldots\}}(z_{g \bb i}^{(\ell)}), 
\end{align}
where $\mathbb{I}_A(\cdot)$ is the indicator function on the set $A$.

Because the conditional Poisson mass function belongs to the one-parameter canonical exponential family with canonical parameter 
\begin{equation}\label{nat_par}
 \vartheta^{(\ell)}_{g\mathbf{b}i}(u) = \alpha + \boldsymbol{\beta}'\boldsymbol{x}^{(\ell)}_{g\mathbf{b}i} + \sigma u, 
\end{equation}
log-partition function $b(\vartheta) = \exp(\vartheta)$, and dispersion $a(\phi) = 1$, integrating out each $\eta^{(\ell)}_{g\mathbf{b}}$ yields the marginal log-likelihood of the $\ell$-th family tree $\mathcal{F}^{(\ell)}$:
\begin{equation}\label{eq:marginal_loglik_parent}
\ell_1(\boldsymbol{\theta}; \mathcal{F}^{(\ell)}) = \sum_{g \ge 1} \sum_{\mathbf{b}} \log \int_{-\infty}^{\infty} \left\{ \prod_{i \in \mathcal{I}^{(\ell)}_{g\mathbf{b}}} \frac{\exp\!\big(z^{(\ell)}_{g\mathbf{b}i}\vartheta^{(\ell)}_{g\mathbf{b}i}(u) - e^{\vartheta^{(\ell)}_{g\mathbf{b}i}(u)}\big)}{z^{(\ell)}_{g\mathbf{b}i}!} \right\} \phi(u)\, \mathrm{d}u,
\end{equation}
where $\phi(\cdot)$ denotes the standard normal density. Let $$\hat{\boldsymbol{\theta}}_{N(0)} = \arg\max_{\boldsymbol{\theta} \in \Theta} \sum_{\ell=1}^{N(0)} \ell_1(\boldsymbol{\theta}; \mathcal{F}^{(\ell)})$$ be the maximum likelihood estimator.

\paragraph{{\bf Case 1: Exact Consistency and Asymptotic Normality as $N(0) \to \infty$ but families sizes remain finite}}

Combining the canonical exponential-family GLMM framework of \cite{jiang2022} with Cram\'er--Wald M-estimation conditions for i.i.d.\ family trees \citep{vandervaart1998asymptotic}, we impose:
\begin{enumerate}
    \item[\textbf{(G1)}] \emph{Parameter Space:} The true parameter $\boldsymbol{\theta}_0 = (\alpha_0, \boldsymbol{\beta}_0', \sigma_0)'$ lies in the interior of a compact set $\Theta \subset \mathbb{R}^{p+1} \times (0, \infty)$, with $\sigma_0 > 0$.
    \item[\textbf{(G2)}] \emph{Moment and Covariate Bounds:} The branching process is subcritical (or observed up to a finite generation $G < \infty$) with $\mathbb{E}_{\boldsymbol{\theta}_0}[S^{(1)}] < \infty$ and $\mathbb{E}_{\boldsymbol{\theta}_0}\!\big[\sum_{g,\mathbf{b},i} Z^{(1)}_{g\mathbf{b}i}\log^+ Z^{(1)}_{g\mathbf{b}i}\big] < \infty$, where $S^{(1)} = \sum_{g,\mathbf{b}} |\mathcal{I}^{(1)}_{g\mathbf{b}}|$ is the total family size, and $\|\boldsymbol{x}^{(1)}_{g\mathbf{b}i}\| \le C_x < \infty$ almost surely.
    \item[\textbf{(G3)}] \emph{Identifiability and Rank:} The covariate design matrix $(1, \boldsymbol{x}^{(1)\prime}_{g\mathbf{b}i})$ has full column rank with positive probability, and there is positive probability that at least one parent produces two or more offspring, i.e., $\mathbb{P}\big(\max_{g,\mathbf{b}} |\mathcal{I}^{(1)}_{g\mathbf{b}}| \ge 2\big) > 0$.
\end{enumerate}

\begin{theorem}\label{thm:parent_gaussian_asymptotics}
Under conditions \textbf{(G1)}--\textbf{(G3)}, as the number of independent founder families $N(0) \to \infty$:
\begin{enumerate}
    \item[\textnormal{(i)}] $\hat{\boldsymbol{\theta}}_{N(0)} \xrightarrow{\mathrm{a.s.}} \boldsymbol{\theta}_0$;
    \item[\textnormal{(ii)}] $\sqrt{N(0)}\,\big(\hat{\boldsymbol{\theta}}_{N(0)} - \boldsymbol{\theta}_0\big) \xrightarrow{\mathrm{d}} \mathcal{N}\!\left(\mathbf{0},\, \mathcal{I}(\boldsymbol{\theta}_0)^{-1}\right)$, where \\$\mathcal{I}(\boldsymbol{\theta}_0) = \mathbb{E}_{\boldsymbol{\theta}_0}\!\big[\nabla_{\boldsymbol{\theta}} \ell_1(\boldsymbol{\theta}_0; \mathcal{F}^{(1)}) \nabla_{\boldsymbol{\theta}} \ell_1(\boldsymbol{\theta}_0; \mathcal{F}^{(1)})'\big]$ is finite and positive definite.
\end{enumerate}
\end{theorem}

\begin{proof}:
Since $\mathcal{F}^{(1)}, \ldots, \mathcal{F}^{(N(0))}$ are i.i.d., we verify global identifiability, dominated convergence, and non-singularity of $\mathcal{I}(\boldsymbol{\theta}_0)$:
\begin{enumerate}
    \item \emph{Identifiability:} For any parent $(g,\mathbf{b})$ with $|\mathcal{I}^{(1)}_{g\mathbf{b}}| \ge 2$, the moment-generating function of $\eta^{(1)}_{g\mathbf{b}} \sim \mathcal{N}(0,1)$ gives $\mathbb{E}_{\boldsymbol{\theta}}[Z^{(1)}_{g\mathbf{b}i} \mid \boldsymbol{x}^{(1)}_{g\mathbf{b}i}] = \exp(\alpha + \boldsymbol{\beta}'\boldsymbol{x}^{(1)}_{g\mathbf{b}i} + \sigma^2/2)$ and $\mathbb{E}_{\boldsymbol{\theta}}[Z^{(1)}_{g\mathbf{b}i} Z^{(1)}_{g\mathbf{b}j} \mid \boldsymbol{x}^{(1)}_{g\mathbf{b}}] = \exp(2\alpha + \boldsymbol{\beta}'(\boldsymbol{x}^{(1)}_{g\mathbf{b}i} + \boldsymbol{x}^{(1)}_{g\mathbf{b}j}) + 2\sigma^2)$ for $i \neq j$. By \textbf{(G3)}, the cross-moment ratio $\exp(\sigma^2)$ uniquely identifies $\sigma > 0$, after which $\log \mathbb{E}_{\boldsymbol{\theta}}[Z^{(1)}_{g\mathbf{b}i} \mid \boldsymbol{x}^{(1)}_{g\mathbf{b}i}] - \sigma^2/2 = \alpha + \boldsymbol{\beta}'\boldsymbol{x}^{(1)}_{g\mathbf{b}i}$ uniquely identifies $(\alpha, \boldsymbol{\beta}')$ via the full-rank condition.
    \item \emph{Smoothness and Integrable Envelopes:} Because $b(\vartheta) = e^{\vartheta}$ is $C^\infty$ and $\phi(u)$ decays super-exponentially, differentiating under the integral sign in \eqref{eq:marginal_loglik_parent} is justified to all orders by the Dominated Convergence Theorem under \textbf{(G1)}--\textbf{(G2)}, ensuring uniform convergence of the normalized log-likelihood and Hessian on $\Theta$.
    \item \emph{Positive Definiteness of $\mathcal{I}(\boldsymbol{\theta}_0)$:} If $\mathbf{c}'\nabla_{\boldsymbol{\theta}} \ell_1(\boldsymbol{\theta}_0; \mathcal{F}^{(1)}) = 0$ a.s.\ for $\mathbf{c} = (c_\alpha, \mathbf{c}_{\boldsymbol{\beta}}', c_\sigma)'$, the conditional score representation
    \begin{equation*}
    \sum_{g,\mathbf{b}} \mathbb{E}_{\boldsymbol{\theta}_0}\!\left[\sum_{i \in \mathcal{I}^{(1)}_{g\mathbf{b}}} \big(Z^{(1)}_{g\mathbf{b}i} - \lambda^{(1)}_{g\mathbf{b}i}(\eta^{(1)}_{g\mathbf{b}})\big)\big(c_\alpha + \mathbf{c}_{\boldsymbol{\beta}}'\boldsymbol{x}^{(1)}_{g\mathbf{b}i} + c_\sigma \eta^{(1)}_{g\mathbf{b}}\big) \,\Big|\, \mathcal{F}^{(1)}\right] = 0 \quad \text{a.s.}
    \end{equation*}
    together with the completeness of the canonical Poisson exponential family, $\sigma_0 > 0$, and \textbf{(G3)} forces $c_\alpha + \mathbf{c}_{\boldsymbol{\beta}}'\boldsymbol{x}^{(1)}_{g\mathbf{b}i} + c_\sigma \eta^{(1)}_{g\mathbf{b}} = 0$, hence $\mathbf{c} = \mathbf{0}$.
\end{enumerate}
The conclusions follow from \citet[Theorems~5.14 and~5.41]{vandervaart1998asymptotic}.
\end{proof}

\paragraph{{\bf Case 2: Consistency and Asymptotic Normality as $N(0) \to \infty$ and families sizes grow}}

In this subsection, we establish conditions to ensure the consistency of the estimator of $\bm{\theta}$ following \cite{jiang2022}. For simplicity, we consider the case of a single covariate, so that $\bm{\theta} = (\alpha, \beta, \sigma)'$.

Let $M = \frac{1}{N(0)}\sum_{\ell = 1}^{N(0)} M^{(\ell)}.$ Then, given \eqref{exp_fam1}, \eqref{nat_par} and the normality of the random effect, the consistency of the estimators can be obtained under the following conditions:

\begin{enumerate}
\item \textbf{Condition 1} The number of families $N(0)$ diverges to $\infty$.
\item \textbf{Condition 2} The within-family sample sizes $M^{(\ell)}$ diverge to $\infty$ in such a way that $M^{(\ell)}/M \rightarrow C^{(\ell)}$ for constants $0<C^{(\ell)} < \infty$. Also, $M/N(0) \rightarrow 0$ as $M$ and $N(0)$ diverge.

    \item \textbf{Condition 3} The distribution of $X_{g \bb i}^{(\ell)}$ is such that

\begin{equation} 
 \mathbb{E} \left[\frac{ \mathbb{E}\left[\max\left\{1,\sqrt{1+(x_{g \bb i}^{(\ell)})^2}\right\}^{8} \max\{1,b''( (\alpha + \eta_{g\bb}^{(\ell)})1 + \beta x_{g \bb i}^{(\ell)})\}^2 \mid  \eta_{g\bb}^{(\ell)}\right]}{\min\left\{1,\mathbb{E}[b''( (\alpha + \eta_{g\bb}^{(\ell)})1 + \beta x_{g \bb i}^{(\ell)}) \mid \eta_{g\bb}^{(\ell)}] \right\}^2 } \right] < \infty. \nonumber 
\end{equation}

\end{enumerate}

Since $b''(x) = e^x$ in our case, Condition 3 becomes
\begin{equation} 
 \mathbb{E} \left[\frac{ \mathbb{E}[\max\left\{1,\sqrt{1+(x_{g \bb i}^{(\ell)})^2}\right\}^{8} \max\{1,\exp\{\alpha +  \beta x_{g \bb i}^{(\ell)}+\eta_{g\bb}^{(\ell)}\}\}^2 \mid  \eta_{g\bb}^{(\ell)}]}{\min\{1,\mathbb{E}[\exp\{\alpha +   \beta x_{g \bb i}^{(\ell)} + \eta_{g\bb}^{(\ell)}\} \mid \eta_{g\bb}^{(\ell)}] \}^2 }\right] < \infty. \nonumber 
\end{equation}

 Assuming uniformly bounded covariates and Gaussian random effects, the derivatives $b'(\cdot)$ and $b''(\cdot)$ admit finite exponential moment bounds, satisfying the smoothness and integrability conditions required for consistency. 


\subsection{Poisson random effect} \label{sec:pois1}

For Poisson distribution of the progeny, we can induce positive correlation among siblings by using a common Poisson random variable generalizing the well known method of the trivariate reduction method (for generating a bivariate distribution). Recall that if we have $N \sim\mbox{Poisson}(\lambda)$ and $M_1, M_2, \ldots M_{K}$ independents $M_i \sim\mbox{Poisson}(\lambda_i)$ and we define $N_i = N + M_i$, then $N_1, \ldots, N_k$ are Poisson random variables with parameters $\lambda+ \lambda_1, \ldots, \lambda+ \lambda_K$, respectively, but they are positively correlated. To understand the history of this formulation, which dates back to M'Kendrick and Holgate, and how it compares to other ways of creating multivariate Poisson distributions (like copulas or mixtures), \cite{inouye2017review} is an exceptional review paper. \cite{karlis2005bivariate} detail how to expand this trivariate reduction formulation into a full bivariate Poisson regression model where the $\lambda_1, \lambda_2,$ and $\lambda$ parameters are modeled using covariates.


For $g \ge 1$, $\ell =1, \ldots, N(0)$, $g \bb i \in \mathcal{I}_{g}^{(\ell)}$, consider now $\eta^{(\ell)}_{g\bb} \sim \mbox{Poisson}(\lambda)$, $\lambda >0$, be iid Poisson random variables and  $Z^{(\ell)}_{g \bb i} \sim \mbox{Poisson}(\lambda_{g \bb i}^{(\ell)})$, where $\lambda_{g \bb i}^{(\ell)} = \exp\{\alpha + \boldsymbol{\beta'} \boldsymbol{x}^{(\ell)}_{g \bb i}\}$. Take 
\begin{equation}
W^{(\ell)}_{g \bb i} = Z^{(\ell)}_{g \bb i}  + \eta^{(\ell)}_{g\bb}
\end{equation}
be the random variables denoting the number of offspring of the $g \bb i$-th element of the generation $g$ of the family $\ell$. A key advantage of modeling the offspring count as the sum of a Poisson component with a covariate-dependent mean and a shared Poisson random effect is its ability to simultaneously capture systematic and unobserved sources of variation. The covariate-dependent component explains how observed characteristics influence the expected number of offspring, providing a flexible regression framework. In contrast, the shared Poisson random effect induces dependence among siblings by representing latent factors that are common to all offspring from the same parent, such as genetic, environmental, or parental characteristics that are not directly observed. This construction naturally accommodates overdispersion and positive intracluster correlation while preserving a simple probabilistic interpretation and computational tractability.

Now, let $\bm{\theta} = (\alpha,\beta_1,\ldots, \beta_p,\lambda)'$ be the vector of $p+2$ parameters, $\bm{w}$ be the vector of observations, $\bm{z}$ and $\bm{\eta}$ be the vectors of latent variables. The complete likelihood function is given by
$$
L(\bm{\theta} \mid \bm{\eta}, \bm{z}) = \prod_{\ell,g,(\bb, i)}  \frac{e^{-\exp\{\alpha + \bm{\beta'} \bm{x}^{(\ell)}_{g \bb i}\}} (\exp\{\alpha + \bm{\beta'} \bm{x}^{(\ell)}_{g \bb i} + \eta_{g\bb}^{(\ell) }\})^{z^{(\ell)}_{g \bb i} }} {z^{(\ell)}_{g \bb i}!} \frac{e^{-\lambda} \lambda^{\eta_{g\bb}^{(\ell)}}} {\eta_{g\bb}^{(\ell)}!}  ,  
$$
but $\bm{\eta}$ and $\mathbf{z}$ are latent variables, which are known only by $\eta_{g\bb}^{(\ell)}+z_{g \bb i}^{(\ell)}$. We know that
$\eta_{g\bb}^{(\ell)}$ given that $\eta_{g\bb}^{(\ell)}+z_{g \bb i}^{(\ell)} = n \sim \mbox{Binomial}(n, \lambda/(\lambda+\lambda_{g \bb i}^{(\ell)})).$

The complete likelihood function is
\begin{align*}
L\big(\bm{\theta}\mid w_{g \bb i}^{(l)},\eta_{g\bb}^{(l)}\big)
&= p\big(w_{g \bb i}^{(l)},\eta_{g\bb}^{(l)}\mid\bm{\theta}\big) = \\[4pt]
&= \prod_{l,g,(\bb, i)}
\frac{\exp\!\big\{-\exp\big(\alpha + \bm{\beta'} \bm{x}_{g \bb i}^{(l)}  \big) - \lambda\big\}
\left[\exp\big(\alpha + \bm{\beta'} \bm{x}_{g \bb i}^{(l)} \big)\right]^{\,w_{g \bb i}^{(l)}-\eta_{g\bb}^{(l)}}\lambda^{\eta_{g\bb}^{(l)}}}{(w_{g \bb i}^{(l)}-\eta_{g\bb}^{(l)})!\eta_{g\bb}^{(l)}!}   
\end{align*}
and the corresponding complete log-likelihood function is 
\begin{align*}
\ell\big(\bm{\theta}\mid w_{g \bb i}^{(l)},\eta_{g\bb}^{(l)}\big) &= \log(L\big(\bm{\theta}\mid w_{g \bb i}^{(l)},\eta_{g\bb}^{(l)}\big)) = \\[4pt]
&= \sum_{l,g,(\bb, i)} \{[-\exp\big(\alpha + \bm{\beta'} \bm{x}_{g \bb i}^{(l)}\big) - \lambda] + (w_{g \bb i}^{(l)}-\eta_{g\bb}^{(l)})(\alpha + \bm{\beta'} \bm{x}_{g \bb i}^{(l)})  \\ 
& \quad \quad \quad\quad \quad +\eta_{g\bb}^{(l)}\log(\lambda) - \log((w_{g \bb i}^{(l)}-\eta_{g\bb}^{(l)})!\eta_{g\bb}^{(l)}!)
\}  .
\end{align*}

\subsubsection{EM estimation}

To perform the step E of the EM algorithm, we need to calculate 
\begin{equation}
    Q(\bm{\theta} \mid \bm{\theta}^{(t)}) = \mathbb{E}_{\eta_{g\bb}^{(l)} \mid w_{g \bb i}^{(l)},\bm{\theta}^{(t)}}[l\big(\bm{\theta}\mid w_{g \bb i}^{(l)},\eta_{g\bb}^{(l)}\big)], \nonumber
\end{equation}
thus
\begin{align*}
Q(\bm{\theta} \mid \bm{\theta}^{(t)}) &= \mathbb{E}_{\eta_{g\bb}^{(l)} \mid w_{g \bb i}^{(l)},\bm{\theta}^{(t)}}[l\big(\bm{\theta}\mid w_{g \bb i}^{(l)},\eta_{g\bb}^{(l)}\big)] = \\
&= \sum_{l,g,(\bb, i)} \{[-\exp\big(\alpha + \bm{\beta'} \bm{x}_{g \bb i}^{(l)}\big) - \lambda] + (w_{g \bb i}^{(l)}-\mathbb{E}_{\eta_{g\bb}^{(l)} \mid w_{g \bb i}^{(l)},\bm{\theta}^{(t)}}(\eta_{g\bb}^{(l)}))(\alpha + \bm{\beta'} \bm{x}_{g \bb i}^{(l)})+ \\
&+\mathbb{E}_{\eta_{g\bb}^{(l)} \mid w_{g \bb i}^{(l)},\bm{\theta}^{(t)}}(\eta_{g\bb}^{(l)})\log(\lambda)  - \mathbb{E}_{\eta_{g\bb}^{(l)} \mid w_{g \bb i}^{(l)},\bm{\theta}^{(t)}}[\log((w_{g \bb i}^{(l)}-\eta_{g\bb}^{(l)})!\eta_{g\bb}^{(l)}!)]
\}  . 
\end{align*}
But $\eta_{g\bb}^{(l)} \mid w_{g \bb i}^{(l)},\bm{\theta}^{(t)} \sim \mathrm{Bin}(w_{g \bb i}^{(l)},\lambda^{(t)}/(\lambda^{(t)}+\lambda_{g \bb i}^{(l)(t)}))$, then 
$$\mathbb{E}_{\eta_{g\bb}^{(l)} \mid w_{g \bb i}^{(l)},\bm{\theta}^{(t)}}(\eta_{g\bb}^{(l)})) = w_{g \bb i}^{(l)}\frac{\lambda^{(t)}}{\lambda^{(t)}+\lambda_{g \bb i}^{(l)(t)}} = w_{g \bb i}^{(l)}\frac{\lambda^{(t)}}{\lambda^{(t)}+\exp\big(\alpha^{(t)} + \bm{\beta'}^{(t)} \bm{x}_{g \bb i}^{(l)}\big)}, $$
then
\begin{align*}
Q(\bm{\theta} \mid \bm{\theta}^{(t)}) 
&= \sum_{l,g,(\bb, i)} \{[-\exp\big(\alpha + \bm{\beta'} \bm{x}_{g \bb i}^{(l)}\big) - \lambda] + \\ 
&+ (w_{g \bb i}^{(l)}-\frac{ w_{g \bb i}^{(l)}\lambda^{(t)}}{\lambda^{(t)}+\exp\big(\alpha^{(t)} + \bm{\beta'}^{(t)} \bm{x}_{g \bb i}^{(l)}\big)})(\alpha + \bm{\beta'} \bm{x}_{g \bb i}^{(l)})+ \\
&+ \frac{ w_{g \bb i}^{(l)}\lambda^{(t)}\log(\lambda)}{\lambda^{(t)}+\exp\big(\alpha^{(t)} + \bm{\beta'}^{(t)} \bm{x}_{g \bb i}^{(l)}\big)}  - \mathbb{E}_{\eta_{g\bb}^{(l)} \mid w_{g \bb i}^{(l)},\bm{\theta}^{(t)}}[\log((w_{g \bb i}^{(l)}-\eta_{g\bb}^{(l)})!\eta_{g\bb}^{(l)}!)]
\}  . 
\end{align*}
Note that it is still necessary to calculate $\mathbb{E}_{\eta_{g\bb}^{(l)} \mid w_{g \bb i}^{(l)},\bm{\theta}^{(t)}}[\log((w_{g \bb i}^{(l)}-\eta_{g\bb}^{(l)})!\eta_{g\bb}^{(l)}!)]$. Analogously to the previous case, we incorporate a MC step into the algorithm to approximate the required expectations.
The M-step  is given by
\begin{equation}
    \bm{\theta}^{(t+1)} = \arg \max Q(\bm{\theta}\mid \bm{\theta}^{(t)}).
\end{equation}

\subsubsection{Asymptotic properties under Poisson random effects}

Unlike standard generalized linear mixed models with continuous Gaussian random effects (e.g., \citealp{jiang2022}), the latent variables $\eta^{(\ell)}_{g\mathbf{b}} \sim \mathrm{Poisson}(\lambda)$ enter the model additively and are discrete. Consequently, we can establish consistency of the maximum likelihood estimator (MLE) $\hat{\boldsymbol{\theta}} = (\hat{\alpha}, \hat{\boldsymbol{\beta}}', \hat{\lambda})'$ directly as the number of independent founder families $N(0) \to \infty$ via classical M-estimation theory \citep{wald1949note, vandervaart1998asymptotic}.

Let $\mathcal{F}^{(\ell)}$ denote the complete observed data for the $\ell$-th family tree, $\ell = 1, \ldots, N(0)$, comprising the covariates $\boldsymbol{x}^{(\ell)}_{g\mathbf{b}i}$ and offspring counts $W^{(\ell)}_{g\mathbf{b}i} = Z^{(\ell)}_{g\mathbf{b}i} + \eta^{(\ell)}_{g\mathbf{b}}$ across generations $g \ge 1$. Because the $N(0)$ founder individuals at generation $0$ are independent, the family trees $\mathcal{F}^{(1)}, \ldots, \mathcal{F}^{(N(0))}$ are independent and identically distributed (i.i.d.).

Conditioned on the parent-level random effects $\eta^{(\ell)}_{g\mathbf{b}}$ and covariates, the individual counts $W^{(\ell)}_{g\mathbf{b}i}$ within sibship $\mathcal{I}^{(\ell)}_{g\mathbf{b}}$ are conditionally independent shifted-Poisson variables supported on $\{\eta^{(\ell)}_{g\mathbf{b}}, \eta^{(\ell)}_{g\mathbf{b}}+1, \ldots\}$. Marginalizing over $\eta^{(\ell)}_{g\mathbf{b}} \sim \mathrm{Poisson}(\lambda)$, the exact marginal probability mass function of a sibship $\boldsymbol{W}^{(\ell)}_{g\mathbf{b}} = (W^{(\ell)}_{g\mathbf{b}i})_{i \in \mathcal{I}^{(\ell)}_{g\mathbf{b}}}$ is given by the finite sum
\begin{equation}\label{eq:sibship_pmf}
p\big(\boldsymbol{w}^{(\ell)}_{g\mathbf{b}} \mid \boldsymbol{x}^{(\ell)}_{g\mathbf{b}}, \boldsymbol{\theta}\big)
= \sum_{k=0}^{m^{(\ell)}_{g\mathbf{b}}} \frac{e^{-\lambda}\lambda^k}{k!} \prod_{i \in \mathcal{I}^{(\ell)}_{g\mathbf{b}}} \frac{\exp\!\big(-\lambda^{(\ell)}_{g\mathbf{b}i}\big)\big(\lambda^{(\ell)}_{g\mathbf{b}i}\big)^{w^{(\ell)}_{g\mathbf{b}i} - k}}{\big(w^{(\ell)}_{g\mathbf{b}i} - k\big)!},
\end{equation}
where $m^{(\ell)}_{g\mathbf{b}} = \min_{i \in \mathcal{I}^{(\ell)}_{g\mathbf{b}}} w^{(\ell)}_{g\mathbf{b}i}$ and $\lambda^{(\ell)}_{g\mathbf{b}i} = \exp(\alpha + \boldsymbol{\beta}'\boldsymbol{x}^{(\ell)}_{g\mathbf{b}i})$. Let $\ell_1(\boldsymbol{\theta}; \mathcal{F}^{(\ell)})$ denote the resulting marginal log-likelihood contribution of the $\ell$-th family. The normalized log-likelihood is
\begin{equation*}
M_{N(0)}(\boldsymbol{\theta}) = \frac{1}{N(0)} \sum_{\ell=1}^{N(0)} \ell_1(\boldsymbol{\theta}; \mathcal{F}^{(\ell)}),
\end{equation*}
with population counterpart $M(\boldsymbol{\theta}) = \mathbb{E}_{\boldsymbol{\theta}_0}\big[\ell_1(\boldsymbol{\theta}; \mathcal{F}^{(1)})\big]$, where $\boldsymbol{\theta}_0 = (\alpha_0, \boldsymbol{\beta}_0', \lambda_0)'$ denotes the true parameter vector.

We impose the following regularity conditions:
\begin{enumerate}
    \item[\textbf{(P1)}] \emph{Parameter Space:} The true parameter $\boldsymbol{\theta}_0$ lies in the interior of a compact set $\Theta \subset \mathbb{R}^{p+1} \times (0, \infty)$.
    \item[\textbf{(P2)}] \emph{Subcriticality and Bounded Covariates:} The branching process is subcritical (or observed up to a finite generation $G$), such that the total family size $|\mathcal{F}^{(1)}|$ has finite exponential moments, and the covariates satisfy $\|\boldsymbol{x}^{(\ell)}_{g\mathbf{b}i}\| \le C_x < \infty$ almost surely.
    \item[\textbf{(P3)}] \emph{Design Full Rank:} Either $\boldsymbol{\beta}_0 \neq \mathbf{0}$ and the design matrix of $\boldsymbol{x}^{(1)}_{g\mathbf{b}i}$ has full column rank with positive probability, or $\mathbb{P}(|\mathcal{I}^{(1)}_{g\mathbf{b}}| \ge 2) > 0$.
\end{enumerate}

\begin{theorem}\label{thm:consistency}
Under conditions \textbf{(P1)}--\textbf{(P3)}, the maximum likelihood estimator given by $\hat{\boldsymbol{\theta}}_{N(0)} = \arg\max_{\boldsymbol{\theta} \in \Theta} M_{N(0)}(\boldsymbol{\theta})$ is strongly consistent as $N(0) \to \infty$, i.e., $\hat{\boldsymbol{\theta}}_{N(0)} \xrightarrow{\mathrm{a.s.}} \boldsymbol{\theta}_0$.
\end{theorem}

\begin{proof}
We verify the conditions of Wald's consistency theorem for i.i.d.\ observations \citep[Theorem~5.14]{vandervaart1998asymptotic}:

\medskip
\noindent\textbf{Step 1: Identifiability.} 
Suppose $p(\mathcal{F}^{(1)} \mid \boldsymbol{\theta}) = p(\mathcal{F}^{(1)} \mid \boldsymbol{\theta}_0)$ almost surely. Taking first and second moments of $W^{(1)}_{g\mathbf{b}i}$ yields
\begin{align*}
\mathbb{E}_{\boldsymbol{\theta}}\!\left[W^{(1)}_{g\mathbf{b}i} \mid \boldsymbol{x}^{(1)}_{g\mathbf{b}i}\right] &= \exp(\alpha + \boldsymbol{\beta}'\boldsymbol{x}^{(1)}_{g\mathbf{b}i}) + \lambda, \\
\mathrm{Cov}_{\boldsymbol{\theta}}\!\left(W^{(1)}_{g\mathbf{b}i}, W^{(1)}_{g\mathbf{b}j} \mid \boldsymbol{x}^{(1)}_{g\mathbf{b}}\right) &= \mathrm{Var}_{\boldsymbol{\theta}}\!\left(\eta^{(1)}_{g\mathbf{b}}\right) = \lambda, \qquad i \neq j \in \mathcal{I}^{(1)}_{g\mathbf{b}}.
\end{align*}
If $\mathbb{P}(|\mathcal{I}^{(1)}_{g\mathbf{b}}| \ge 2) > 0$, equating within-sibship covariances immediately gives $\lambda = \lambda_0$. Subtracting $\lambda_0$ from the conditional expectation and taking logarithms yields $\alpha + \boldsymbol{\beta}'\boldsymbol{x}^{(1)}_{g\mathbf{b}i} = \alpha_0 + \boldsymbol{\beta}_0'\boldsymbol{x}^{(1)}_{g\mathbf{b}i}$, which implies $(\alpha, \boldsymbol{\beta}) = (\alpha_0, \boldsymbol{\beta}_0)$ by full column rank of the covariate design. Alternatively, if $|\mathcal{I}^{(1)}_{g\mathbf{b}}| = 1$ almost surely, the non-linearity of $u \mapsto e^u$ combined with $\boldsymbol{\beta}_0 \neq \mathbf{0}$ and variation in $\boldsymbol{x}^{(1)}_{g\mathbf{b}i}$ uniquely separates the exponential slope/scale $(\alpha, \boldsymbol{\beta})$ from the additive shift $\lambda$. By Jensen's inequality and strict concavity of the logarithm, $M(\boldsymbol{\theta}) < M(\boldsymbol{\theta}_0)$ for all $\boldsymbol{\theta} \neq \boldsymbol{\theta}_0$.

\medskip
\noindent\textbf{Step 2: Continuity and Integrable Envelope.}
By \textbf{(P1)} and \textbf{(P2)}, for all $\boldsymbol{\theta} \in \Theta$, there exist constants $0 < \underline{\lambda} \le \overline{\lambda} < \infty$ and $0 < \underline{\mu} \le \overline{\mu} < \infty$ such that $\lambda \in [\underline{\lambda}, \overline{\lambda}]$ and $\lambda^{(1)}_{g\mathbf{b}i} \in [\underline{\mu}, \overline{\mu}]$. Clearly, $\boldsymbol{\theta} \mapsto \ell_1(\boldsymbol{\theta}; \mathcal{F}^{(1)})$ is continuous on $\Theta$. Furthermore, bounding the $k=0$ term from below in \eqref{eq:sibship_pmf} and bounding each Poisson factor from above by $1$, we obtain
\begin{equation*}
-\sum_{g,\mathbf{b}} \left( \overline{\lambda} + \sum_{i \in \mathcal{I}^{(1)}_{g\mathbf{b}}} \big(\overline{\mu} + W^{(1)}_{g\mathbf{b}i}|\log\underline{\mu}| + \log(W^{(1)}_{g\mathbf{b}i}!)\big) \right)
\le \ell_1(\boldsymbol{\theta}; \mathcal{F}^{(1)}) \le 0.
\end{equation*}
Using Stirling's bound $\log(w!) \le w \log w$ and the finite moment assumptions in \textbf{(P2)}, it follows that $\mathbb{E}_{\boldsymbol{\theta}_0}\big[\sup_{\boldsymbol{\theta} \in \Theta} |\ell_1(\boldsymbol{\theta}; \mathcal{F}^{(1)})|\big] < \infty$.

\medskip
\noindent\textbf{Step 3: Uniform Convergence.}
Since $\Theta$ is compact, $\ell_1(\boldsymbol{\theta}; \mathcal{F}^{(1)})$ is continuous in $\boldsymbol{\theta}$, and $\sup_{\boldsymbol{\theta} \in \Theta} |\ell_1(\boldsymbol{\theta}; \mathcal{F}^{(1)})|$ is integrable, the Uniform Strong Law of Large Numbers \citep{jennrich1969asymptotic} implies
\begin{equation*}
\sup_{\boldsymbol{\theta} \in \Theta} \big|M_{N(0)}(\boldsymbol{\theta}) - M(\boldsymbol{\theta})\big| \xrightarrow{\mathrm{a.s.}} 0 \quad \text{as } N(0) \to \infty.
\end{equation*}
Combining uniform convergence on the compact set $\Theta$ with the continuity of $M(\boldsymbol{\theta})$ and the unique global maximizer $\boldsymbol{\theta}_0$ established in Step~1, it follows that $\hat{\boldsymbol{\theta}}_{N(0)} \xrightarrow{\mathrm{a.s.}} \boldsymbol{\theta}_0$.
\end{proof}

\section{Models and Estimation procedure for multitype branching processes}

Suppose that the individuals involved in a branching process are not all alike, for example they can be of 2 types (depression vs non-depression) or several levels of depression. Let the types be $t=1, \ldots, m$. \\
 
 Let $\mathbf{N} = (N(1), \ldots, N(m)) \sim \mbox{multinomial}(R,\mathbf{p})$ be an $m$-dimensional vector such that $N(i)$ is the number of individuals of type $i$ in the multinomial vector.
 
 Let $\balpha=(\alpha_1, \ldots, \alpha_m)$ and $\bbeta=(\bbeta_1, \ldots, \bbeta_m)$ be the parameters to be estimated. We are assuming that every ``parent"  has $d$ covariates that influence the progeny rate, thus $\alpha_j \in \R$ and  $\bbeta_j \in \R^d$, for $j=1, \ldots, m$. For example, we could consider only the parent from the family line and covariates as sex, age, etc or the ``parent" as the couple and covariates from both parents. 
 
 {\bf Notation:} $\lambda(\bx,t) = \exp(\alpha_t + \bm{\beta'} \bm{x}) $ for $\bx \in \mathbb{R}^p$ and $\mathbf{p}(x,t)=(p_{t1}, \ldots, p_{tm})$ the offspring probability distribution for a parent of type $t$. 
 
Consider $N(0)$ independent parents at generation 0. In the multitype case, we have to keep track not only of the covariates but also of the types of each individual. Therefore, let $\xi_{0\mathbf{1}1}^{(\ell)}=(\bx_{0\mathbf{1}1}^{(\ell)},t_{0\mathbf{1}1}^{(\ell)})$, for $\ell = 1, \ldots, N(0)$  be the covariates and the types of the generation 0 ( such as sex, age, genetic marker)  of a multitype branching process starting with $N(0)$ individuals.

For $\ell = 1, \ldots, N(0)$, let $ Z^{(\ell)}_{0\mathbf{1}1} \sim \mbox{Poisson}(\lambda_{0\mathbf{1}1}^{(\ell)})$ where $\lambda_{0\mathbf{1}1}^{(\ell)} = \lambda(\xi_{0\mathbf{1}1}^{(\ell)})$
be independent random variables denoting the number of children of the $\ell$th element of the generation zero, and index these children as $\mathcal{I}_{0\mathbf{1}1}^{(\ell)} = \{1\mathbf{1},1\mathbf{1}2, \ldots, 1{\mathbf 1}N^{(\ell)}_{0\mathbf{1}1}\}$ . Let $\mathcal{I}_1^{(\ell)} = \cup_{i,\bb}\mathcal{I}_{0\bb i}^{(\ell)}$. The indexing follows the same reasoning as before.

For each $g \bb i \in \mathcal{I}_1^{(\ell)}$, generate $\cN_{g \bb i}= W_{g \bb i}^{(\ell)} \sim \mbox{multinomial}(1,\mathbf{p}(\xi_{0\mathbf{1}1}^{(\ell)}))$. Let $t_{g \bb i}^{(\ell)} = k$ if $W_{g \bb i}^{(\ell)}(k)=1$, that is the type of individual $g \bb i$ is $k$. Denote $\xi^{(\ell)}_{g \bb i} = (\bx^{(\ell)}_{g \bb i},t^{(\ell)}_{g \bb i})$ the vector of covariates and type of individual $g \bb i \in \mathcal{I}_{0\mathbf{1}1}^{(\ell)}$  of the generation 1.

This process continues until the observed $M^{(\ell)}$-th generation.

\subsection{Independent case}

In this case, as in Section \ref{sec:ind1}, we consider the siblings to procriate independently. 

For $g \ge 1$, $\ell =1, \ldots, N(0)$, $g \bb i \in \mathcal{I}_{g}^{(\ell)}$,  let $\eta_{g\bb}^{(\ell)} \sim \mbox{Poisson}(\lambda)$ and $Z^{(\ell)}_{g \bb i} \sim \mbox{Poisson}(\lambda_{g \bb i}^{(\ell)})$ where $\lambda_{g \bb i}^{(\ell)} = \lambda(\xi_{g \bb i}^{(\ell)})$,  be iid random variables. Let $Z^{(\ell)}_{g \bb i} = \eta_{g\bb}^{(\ell)}+Z^{(\ell)}_{g \bb i} $ denote the number of children of the $g \bb i$-th element of the generation $g$ of the family $\ell$.

 For each $(g+1)bi \in \mathcal{I}_{g+1}^{(\ell)}$, generate $\cN_{(g+1)bi}= W_{(g+1)bi}^{(\ell)} \sim \mbox{multinomial}(1,\mathbf{p}(\xi_{(g+1)bi}^{(\ell)}))$. Let $t_{(g+1)bi}^{(\ell)} = k$ if $W_{(g+1)bi}^{(\ell)}(k)=1$, that is the type of individual $(g+1)bi$ is $k$. 
and denote $\xi^{(\ell)}_{(g+1)bi} = (\bx^{(\ell)}_{(g+1)bi},t^{(\ell)}_{(g+1)bi})$ the vector of covariates of individual $(g+1)bi \in \mathcal{I}_{(g+1)}^{(\ell)}$  of the generation $g+1$.

Assuming every generation is independent, the likelihood can be written as:

\begin{eqnarray*}
L(\balpha, \bbeta|\mathbf{z},\mathbf{\cN}) &=& \prod_{\ell = 1}^{N(0)} \prod_{g=0}^{M^{(\ell)}-1} \prod_{(\bb, i): g \bb i \in \mathcal{I}_g^{(\ell)} } \frac{\exp(- \lambda(\xi_{g \bb i}^{(\ell)})) (\lambda(\xi_{g \bb i}^{(\ell)}))^{Z^{(\ell)}_{g \bb i} }} {Z^{(\ell)}_{g \bb i}!} \times \\
&& \quad \quad \quad  \quad \quad \quad   \mathbf{p}_1(\xi_{g \bb i}^{(\ell)})^{\mathcal{N}_{g \bb i}(1)} \ldots \mathbf{p}_m(\xi_{(i-1)j})^{\cN_{g \bb i}^{(\ell)}(m)},
 \end{eqnarray*}
 and the log-likelihood is 
 \begin{eqnarray}
 \ell(\balpha,\bbeta|\mathbf{z},\mathbf{\cN}) & \propto &  \sum_{\ell = 1}^{N(0)} \sum_{g=0}^{M^{(\ell)}-1} \sum_{(\bb, i): g \bb i \in \mathcal{I}_g^{(\ell)}} \left(- \lambda(\xi_{g \bb i}^{(\ell)}) +  Z^{(\ell)}_{g \bb i} \log \lambda(\xi_{g \bb i}^{(\ell)}) \right) + \nonumber \\
 && \quad + \cN_{g \bb i}^{(\ell)}(1) \log(\mathbf{p}_1(\xi_{g \bb i}^{(\ell)})) +  \ldots +  \cN_{g \bb i}^{(\ell)}(m) \log(\mathbf{p}_m(\xi_{g \bb i}^{(\ell)})) ,  \label{eq:loglike1}
\end{eqnarray}

\subsection{Normal random effect}
The complete likelihood function is
\begin{eqnarray*}
\lefteqn{L\big(\bm{\theta}\mid Z_{g \bb i}^{(l)},\boldsymbol{r}_{g \bb i}^{(l)},\eta_{g\bb}^{(l)}\big) = } \\
&& \prod_{l,g,b,i} \binom{Z_{g \bb i}^{(l)}}{r_{g \bb i1}^{(l)},\ldots,r_{g \bb iK}^{(l)} } p_1^{r_{g \bb i1}^{(l)}}(x_{g \bb i}^{(l)})\ldots p^{r_{g \bb iK}^{(l)}}_{K}(x_{g \bb i}^{(l)}) \frac{\lambda^{Z_{g \bb i}^{(l)}}e^{-\lambda}}{Z_{g \bb i}^{(l)}!} \frac{e^{-(\eta_{g\bb}^{(l)})^2/2}}{\sigma\sqrt{2\pi}}, 
\end{eqnarray*}
where $\sum_{k=1}^{K} r_{g \bb ik}^{(l)} = Z_{g \bb i}^{(l)}$ and
\begin{equation}
    p_k(x_{g \bb i}^{(l)}) = \frac{\exp\{\alpha_k + \beta_k x_{g \bb i}^{(l)}+\eta_{g\bb}^{(l)}\}}{1+\sum_{j=1}^{K-1} \exp\{\alpha_j + \beta_j x_{g \bb i}^{(l)}+\eta_{g\bb}^{(l)}\}}, \hspace{0.5cm} k=1,\ldots,K-1,
\end{equation}
and
\begin{equation}
    p_K(x_{g \bb i}^{(l)}) = \frac{1}{1+\sum_{j=1}^{K-1} \exp\{\alpha_j + \beta_j x_{g \bb i}^{(l)}+\eta_{g\bb}^{(l)}\}}.
\end{equation}

The corresponding log-likelihood function is
\begin{align*}
    \ell\big(\bm{\theta}\mid Z_{g \bb i}^{(l)},\boldsymbol{r}_{g \bb i}^{(l)},\eta_{g\bb}^{(l)}\big) &= \sum_{l,g,b,i}[ \log\binom{Z_{g \bb i}^{(l)}}{r_{g \bb i1}^{(l)},\ldots,r_{g \bb iK}^{(l)}} 
   + \sum_{k=1}^{K} r_{g \bb ik}^{(l)} \log(p_k(x_{g \bb i}^{(l)})) + \\ &+ Z_{g \bb i}^{(l)}\log(\lambda) - \lambda - \log(Z_{g \bb i}^{(l)}!) - \frac{(\eta_{g\bb}^{(l)})^2}{2\sigma^2}] - \frac{n}2{\log(2\pi\sigma^2)},
\end{align*}
where
\begin{align*}
    \sum_{k=1}^{K} r_{g \bb ik}^{(l)} \log(p_k(x_{g \bb i}^{(l)})) &= \sum_{k=1}^{K-1} r_{g \bb ik}^{(l)} (\alpha_k + \beta_k x_{g \bb i}^{(l)}+\eta_{g\bb}^{(l)}) - \\
    & \quad - \sum_{k=1}^{K} r_{g \bb ik}^{(l)} \log\left(1+\sum_{j=1}^{K-1} \exp\{\alpha_j + \beta_j x_{g \bb i}^{(l)}+\eta_{g\bb}^{(l)}\}\right)  \\
    &= \sum_{k=1}^{K-1} r_{g \bb ik}^{(l)} (\alpha_k + \beta_k x_{g \bb i}^{(l)}+\eta_{g\bb}^{(l)}) - \\
    & \quad - Z_{g \bb i}^{(l)}\log\left(1+\sum_{j=1}^{K-1} \exp\{\alpha_j + \beta_j x_{g \bb i}^{(l)}+\eta_{g\bb}^{(l)}\}\right).
\end{align*}
\subsubsection{EM estimation}
The E-step is
\begin{align*}
Q(\bm{\theta} \mid \bm{\theta}^{(t)}) &= \mathbb{E}_{\eta_{g\bb}^{(l)} \mid Z_{g \bb i}^{(l)},\boldsymbol{r}_{g \bb i}^{(l)},\bm{\theta}^{(t)}}[l\big(\bm{\theta}\mid Z_{g \bb i}^{(l)},\boldsymbol{r}_{g \bb i}^{(l)},\eta_{g\bb}^{(l)}\big)] = \\
&= \sum_{l,g,b,i}[ \log\binom{Z_{g \bb i}^{(l)}}{r_{g \bb i1}^{(l)},\ldots,r_{g \bb iK}^{(l)}} 
   +  \mathbb{E}_{\eta_{g\bb}^{(l)} \mid Z_{g \bb i}^{(l)},\boldsymbol{r}_{g \bb i}^{(l)},\bm{\theta}^{(t)}}\left(\sum_{k=1}^{K} r_{g \bb ik}^{(l)} \log(p_k(x_{g \bb i}^{(l)})) \right)+ \\ &+ Z_{g \bb i}^{(l)}\log(\lambda) - \lambda - \log(Z_{g \bb i}^{(l)}!) - \frac{ \mathbb{E}_{\eta_{g\bb}^{(l)} \mid Z_{g \bb i}^{(l)},\boldsymbol{r}_{g \bb i}^{(l)},\bm{\theta}^{(t)}}(\eta_{g\bb}^{(l)})^2}{2\sigma^2}] - \frac{n}2{\log(2\pi\sigma^2)},
\end{align*}
where
\begin{eqnarray*}
 \lefteqn{\mathbb{E}_{\eta_{g\bb}^{(l)} \mid Z_{g \bb i}^{(l)},\boldsymbol{r}_{g \bb i}^{(l)},\bm{\theta}^{(t)}} \left(  \sum_{k=1}^{K} r_{g \bb ik}^{(l)} \log(p_k(x_{g \bb i}^{(l)})) \right)= } \\
 &=& \sum_{k=1}^{K-1} r_{g \bb ik}^{(l)} (\alpha_k + \beta_k x_{g \bb i}^{(l)} +\mathbb{E}_{\eta_{g\bb}^{(l)} \mid Z_{g \bb i}^{(l)},\boldsymbol{r}_{g \bb i}^{(l)},\bm{\theta}^{(t)}}(\eta_{g\bb}^{(l)})) - \\
    &&- \sum_{k=1}^{K} r_{g \bb ik}^{(l)} \log\left(1+\sum_{j=1}^{K-1} \mathbb{E}_{\eta_{g\bb}^{(l)} \mid Z_{g \bb i}^{(l)},\boldsymbol{r}_{g \bb i}^{(l)},\bm{\theta}^{(t)}}(\exp\{\alpha_j + \beta_j x_{g \bb i}^{(l)}+\eta_{g\bb}^{(l)}\})\right) = \\
    &=& \sum_{k=1}^{K-1} r_{g \bb ik}^{(l)} (\alpha_k + \beta_k x_{g \bb i}^{(l)}+ \mathbb{E}_{\eta_{g\bb}^{(l)} \mid Z_{g \bb i}^{(l)},\boldsymbol{r}_{g \bb i}^{(l)},\bm{\theta}^{(t)}}(\eta_{g\bb}^{(l)})) - \\
    &&- Z_{g \bb i}^{(l)}\log\left(1+\sum_{j=1}^{K-1} \mathbb{E}_{\eta_{g\bb}^{(l)} \mid Z_{g \bb i}^{(l)},\boldsymbol{r}_{g \bb i}^{(l)},\bm{\theta}^{(t)}}(\exp\{\alpha_j + \beta_j x_{g \bb i}^{(l)}+\eta_{g\bb}^{(l)}\})\right).
\end{eqnarray*}

Then the E-step requires the calculation of 

$$\mathbb{E}_{\eta_{g\bb}^{(l)} \mid Z_{g \bb i}^{(l)},\boldsymbol{r}_{g \bb i}^{(l)},\bm{\theta}^{(t)}}(\eta_{g\bb}^{(l)}),  \mathbb{E}_{\eta_{g\bb}^{(l)} \mid Z_{g \bb i}^{(l)},\boldsymbol{r}_{g \bb i}^{(l)},\bm{\theta}^{(t)}}((\eta_{g\bb}^{(l)})^2)$$
and
$$\mathbb{E}_{\eta_{g\bb}^{(l)} \mid Z_{g \bb i}^{(l)},\boldsymbol{r}_{g \bb i}^{(l)},\bm{\theta}^{(t)}}(\exp\{\alpha_j + \beta_j x_{g \bb i}^{(l)}+\eta_{g\bb}^{(l)}\}).$$ 

But 

\begin{align*}
p(\eta_{g\bb}^{(l)} \mid Z_{g \bb i}^{(l)},\boldsymbol{r}_{g \bb i}^{(l)},\bm{\theta}^{(t)}) &\propto p(Z_{g \bb i}^{(l)},\boldsymbol{r}_{g \bb i}^{(l)} \mid \eta_{g\bb}^{(l)},\bm{\theta}^{(t)}) p(\eta_{g\bb}^{(l)} \mid \bm{\theta}^{(t)}) = \\
&=p_1^{r_{g \bb i1}^{(l)}}(x_{g \bb i}^{(l)})\ldots p^{r_{g \bb iK}^{(l)}}_{K}(x_{g \bb i}^{(l)}) \frac{(\lambda^{(t)})^{Z_{g \bb i}^{(l)}}e^{-(\lambda^{(t)})}}{Z_{g \bb i}^{(l)}!} \frac{e^{-(\eta_{g\bb}^{(l)})^2/2}}{\sigma^{(t)}\sqrt{2\pi}}, 
\end{align*}
where
\begin{equation}
    p_k(x_{g \bb i}^{(l)}) = \frac{\exp\{\alpha^{(t)}_k + \beta_k^{(t)} x_{g \bb i}^{(l)}+\eta_{g\bb}^{(l)}\}}{1+\sum_{j=1}^{K-1} \exp\{\alpha_j^{(t)} + \beta_j^{(t)} x_{g \bb i}^{(l)}+\eta_{g\bb}^{(l)}\}}, \hspace{0.5cm} k=1,\ldots,K-1,
\end{equation}
and
\begin{equation}
    p_K(x_{g \bb i}^{(l)}) = \frac{1}{1+\sum_{j=1}^{K-1} \exp\{\alpha_j^{(t)} + \beta_j^{(t)} x_{g \bb i}^{(l)}+\eta_{g\bb}^{(l)}\}}.
\end{equation}

then, following a procedure similar to that adopted in the previous cases, we employ a MC step to approximate the corresponding expectations.

The M-step  is given by
\begin{equation}
    \bm{\theta}^{(t+1)} = \arg \max Q(\bm{\theta}\mid \bm{\theta}^{(t)}). \nonumber
\end{equation}
\subsection{Poisson random effect}

Similarly to Section \ref{sec:pois1} we will induce positive correlation among siblings by introducing an additive Poisson random effect.  For $g \ge 1$, $\ell =1, \ldots, N(0)$, $g \bb i \in \mathcal{I}_{g}^{(\ell)}$,  let $\eta_{g\bb}^{(\ell)} \sim \mbox{Poisson}(\lambda)$ and $Z^{(\ell)}_{g \bb i} \sim \mbox{Poisson}(\lambda_{g \bb i}^{(\ell)})$ where $\lambda_{g \bb i}^{(\ell)} = \lambda(\xi_{g \bb i}^{(\ell)})$,  be iid random variables. Let $Z^{(\ell)}_{g \bb i} = \eta_{g\bb}^{(\ell)}+Z^{(\ell)}_{g \bb i} $ denote the number of children of the $g \bb i$-th element of generation $g$ of the family $\ell$. 

For each $(g+1)\bb i \in \mathcal{I}_{g+1}^{(\ell)}$, generate $\cN_{(g+1)\bb i}= W_{(g+1)\bb i}^{(\ell)} \sim \mbox{multinomial}(1,\mathbf{p}(\xi_{(g+1)\bb i}^{(\ell)}))$. Let $t_{(g+1)\bb i}^{(\ell)} = k$ if $W_{(g+1)\bb i}^{(\ell)}(k)=1$, that is the type of individual $(g+1)\bb i$ is $k$. 
and denote $\xi^{(\ell)}_{(g+1)\bb i} = (\bx^{(\ell)}_{(g+1)\bb i},t^{(\ell)}_{(g+1)\bb i})$ the vector of covariates of individual $(g+1)\bb i \in \mathcal{I}_{(g+1)}^{(\ell)}$  of the generation $g+1$

Assuming every generation is independent, the likelihood can be written as:

\begin{eqnarray*}
L(\balpha, \bbeta|\mathbf{Z},\mathbf{\eta},\mathbf{\cN}) &=& \prod_{\ell = 1}^{N(0)} \prod_{g=0}^{M^{(\ell)}-1} \prod_{(\bb, i): g \bb i \in \mathcal{I}_g^{(\ell)} } \frac{\exp(- \lambda(\xi_{g \bb i}^{(\ell)})) (\lambda(\xi_{g \bb i}^{(\ell)}))^{Z^{(\ell)}_{g \bb i} }} {Z^{(\ell)}_{g \bb i}!} \times \\
&& \quad \quad \quad  \quad \quad \quad   \mathbf{p}_1(\xi_{g \bb i}^{(\ell)})^{\mathcal{N}_{g \bb i}(1)} \ldots \mathbf{p}_m(\xi_{(i-1)j})^{\cN_{g \bb i}^{(\ell)}(m)} \frac{e^{-\lambda} \lambda^{\eta_{g\bb}^{(\ell)}}} {\eta_{g\bb}^{(\ell)}!}
 \end{eqnarray*}

Again $\mathbf{\eta}$ and $\mathbf{Z}$ are latent variables, which are known only by $Z_{g \bb i}^{(\ell)} = \eta_{g\bb}^{(\ell)}+Z_{g \bb i}^{(\ell)}$. We know that
$\eta_{g\bb}^{(\ell)}$ given that $\eta_{g\bb}^{(\ell)}+Z_{g \bb i}^{(\ell)} = n \sim \mbox{Binomial}(n, \lambda/(\lambda+\lambda_{g \bb i}^{(\ell)})).$ \\

\subsubsection{EM estimation}

In this case, we can use the EM-algorithm to estimate the parameters. Denote $\boldsymbol{\theta}=(\balpha,\bbeta,\lambda)$. On the $k$th iteration of the algorithm 

\begin{itemize}
\item [{\bf E-step}] Compute $Q(\boldsymbol{\theta}| \boldsymbol{\theta}^{(k)})$ where
$$Q(\boldsymbol{\theta}| \boldsymbol{\theta}^{(k)}) = \E_{\boldsymbol{\theta}^{(k)}}\left(\log L(\boldsymbol{\theta}|\mathbf{Z},\mathbf{\eta},\mathbf{\cN}) \right).$$

In this case,

\begin{eqnarray}
\lefteqn{Q(\boldsymbol{\theta}| \boldsymbol{\theta}^{(k)}) =} \nonumber \\
&=& \sum_{\ell = 1}^{N(0)} \sum_{g=0}^{M^{(\ell)}-1} \sum_{(\bb, i): g \bb i \in \mathcal{I}_g^{(\ell)} }   \E_{\boldsymbol{\theta}^{(k)}}\left( - \lambda(\xi_{g \bb i}^{(\ell)}) +  Z^{(\ell)}_{g \bb i} \log(\lambda(\xi_{g \bb i}^{(\ell)})) -  \log(Z^{(\ell)}_{g \bb i}!)  \right. \nonumber \\
 && \quad \quad \quad  \quad \quad \quad + \cN_{g \bb i}(1) \log(\mathbf{p}_1(\xi_{g \bb i}^{(\ell)})) +  \ldots + \cN_{g \bb i}^{(\ell)}(m)\log(  \mathbf{p}_m(\xi_{(i-1)j}))  \nonumber \\
&&\quad \quad \quad  \quad \quad \quad   \left.  -\lambda + \eta_{g\bb}^{(\ell)} \log(\lambda) - \log(\eta_{g\bb}^{(\ell)}!) \right) \nonumber \\
&=& \sum_{\ell = 1}^{N(0)} \sum_{g=0}^{M^{(\ell)}-1} \hspace{-2mm} \sum_{(\bb, i): g \bb i \in \mathcal{I}_g^{(\ell)} }  \hspace{-5mm}  - \lambda(\xi_{g \bb i}^{(\ell)}) +  \E_{\boldsymbol{\theta}^{(k)}}(Z^{(\ell)}_{g \bb i}|Z^{(\ell)}_{g \bb i}) \log(\lambda(\xi_{g \bb i}^{(\ell)})) \nonumber \\ 
&& \quad \quad \quad  \quad \quad \quad \quad \quad   -   \E_{\boldsymbol{\theta}^{(k)}}(\log(Z^{(\ell)}_{g \bb i}!)|Z^{(\ell)}_{g \bb i})  \nonumber \\
 && \quad \quad \quad  \quad \quad \quad + \cN_{g \bb i}(1) \log(\mathbf{p}_1(\xi_{g \bb i}^{(\ell)})) +  \ldots + \cN_{g \bb i}^{(\ell)}(m)\log(\mathbf{p}_m(\xi_{(i-1)j}))  \nonumber \\
 &&\quad \quad \quad  \quad \quad \quad    -\lambda + \E_{\boldsymbol{\theta}^{(k)}}(\eta_{g\bb}^{(\ell)}|Z^{(\ell)}_{g \bb i}) \log(\lambda) -  \E_{\boldsymbol{\theta}^{(k)}}(\log(\eta_{g\bb}^{(\ell)}!) |Z^{(\ell)}_{g \bb i}) \nonumber \\
&=& \sum_{\ell = 1}^{N(0)} \sum_{g=0}^{M^{(\ell)}-1} \hspace{-2mm} \sum_{(\bb, i): g \bb i \in \mathcal{I}_g^{(\ell)} }   - \lambda(\xi_{g \bb i}^{(\ell)}) + \frac{Z^{(\ell)}_{g \bb i} \lambda(\xi_{g \bb i}^{(\ell)})}{\lambda+\lambda(\xi_{g \bb i}^{(\ell)})}  \log(\lambda(\xi_{g \bb i}^{(\ell)})) \nonumber \\
&& \quad \quad \quad  \quad \quad \quad  -  \E_{\boldsymbol{\theta}^{(k)}}(\log(Z^{(\ell)}_{g \bb i}!)|Z_{g \bb i}^{(\ell)})   \nonumber \\
&& \quad \quad \quad  \quad \quad \quad + \cN_{g \bb i}(1) \log(\mathbf{p}_1(\xi_{g \bb i}^{(\ell)})) +  \ldots + \cN_{g \bb i}^{(\ell)}(m)\log(  \mathbf{p}_m(\xi_{(i-1)j}))  \nonumber \\
 &&\quad \quad \quad  \quad \quad \quad   -\lambda + \frac{Z^{(\ell)}_{g \bb i} \lambda}{\lambda+\lambda(\xi_{g \bb i}^{(\ell)})} \log(\lambda) -\E_{\boldsymbol{\theta}^{(k)}}(\log(\eta_{g\bb}^{(\ell)})!|Z^{(\ell)}_{g \bb i}) , \nonumber
\end{eqnarray}

where $\boldsymbol{\theta}^{(k)}=(\balpha^{(k)}, \bbeta^{(k)}, \lambda$ and $\lambda(\bx,t) =  \alpha^{(k)}_t + \bx^{\top}\bbeta^{(k)}_t)$.



\item [{\bf M-step}] Choose $\boldsymbol{\theta}^{(k+1)}$ to be any value of $\boldsymbol{\theta}$ that maximizes $Q(\boldsymbol{\theta}| \boldsymbol{\theta}^{(k)})$.
\end{itemize}

\section{Simulation studies}

To assess the finite-sample performance of the proposed EM-based estimation procedure, a simulation study was conducted. Four different scenarios were considered, corresponding to unitype and multitype branching processes with either normal or Poisson random effects. For each scenario, datasets were generated under known parameter values and the proposed methodology was used to estimate the model parameters. The performance of the estimators was evaluated in terms of empirical bias and variability under different combinations of  numbers of generations and families: we considered $g = 3, 5$ and $7$ and $\ell = 1, 5, 20$ and $100$. Further, we considered three covariates $p = 3$ and $200$ replicates were run in each combination of generations and families in the four cases. 

In addition, for the random-effect models, we investigated the impact of misspecification by comparing the proposed approach with a model that incorrectly assumes independence among observations. This comparison allows us to assess the importance of accounting for latent heterogeneity in branching process models and to quantify the gains achieved by incorporating the appropriate dependence structure.

\subsection{Unitype branching processes}

\subsubsection{Normal random effect}

For the branching process under normal random effect, we considered $\boldsymbol{\theta} = [1, 0.5, 0.2, -0.5]'$ and $\sigma = 0.5$ to generate the process. Parameter estimation was performed using the Monte Carlo Expectation-Maximization (MCEM) algorithm, initialized at $\boldsymbol{\theta}^{(0)}=[0,0,0,0,1]'$. In the E-step, conditional expectations were approximated using importance sampling with 100 Monte Carlo draws per individual, while the M-step was carried out using the so called Broyden–Fletcher–Goldfarb–Shanno (BFGS) optimization algorithm. The maximum number of MCEM iterations was set to $500$, with convergence declared when the maximum absolute difference between consecutive parameter estimates was below $10^{-6}$.

The means and standard errors of the parameter estimates are reported in Table~\ref{tab:unitype_normal_1}. Overall, the estimation accuracy improves rapidly as the number of families increases. When $\ell = 1$, substantial variability is observed in the regression parameter estimates, suggesting that the limited amount of information available in this scenario compromises the precision of the estimation procedure, particularly for the random-effect structure. However, even for $\ell = 5$, the mean estimates are already close to the true parameter values, with considerably improved precision. These results suggest that the proposed estimation procedure achieves satisfactory performance with a relatively small number of families, exhibiting rapid improvement as it increases.

\begin{table}[H]
\centering
\begin{tabular}{c c c c c c}
\hline
Parameter & $g$ & $\ell=1$ & $\ell=5$ & $\ell=20$ & $\ell=100$ \\ \hline

$\alpha=1.0$
& 3  & -0.0301 (3.1064) & 0.9716 (0.1320) & 1.0027 (0.0438) & 1.0041 (0.0196) \\
& 5  & 0.1721 (2.2291) & 0.9912 (0.1456) & 1.0060 (0.0101) & 1.0008 (0.0045) \\
& 7  & 0.9824 (0.4216) & 0.9983 (0.0214) & 1.0005 (0.0032) & 1.0001 (0.0014) \\ \hline

$\beta_1=0.5$
& 3  & 0.6112 (3.0605) & 0.4972 (0.1047) & 0.5003 (0.0444) & 0.5002 (0.0186) \\
& 5  & 0.6313 (1.4101) & 0.4983 (0.0647) & 0.5019 (0.0104) & 0.5004 (0.0046) \\
& 7  & 0.5086 (0.2863) & 0.4996 (0.0152) & 0.5002 (0.0031) & 0.5000 (0.0013) \\ \hline

$\beta_2=0.2$
& 3  & 0.1425 (1.9469) & 0.2011 (0.0941) & 0.1983 (0.0422) & 0.2018 (0.0175) \\
& 5  & 0.3422 (2.1503) & 0.2026 (0.0275) & 0.2003 (0.0105) & 0.2001 (0.0047) \\
& 7  & 0.2153 (0.3158) & 0.2008 (0.0136) & 0.2001 (0.0030) & 0.2000 (0.0013) \\ \hline

$\beta_3=-0.5$
& 3  & -0.8441 (3.0334) & -0.5164 (0.0964) & -0.4967 (0.0448) & -0.5002 (0.0178) \\
& 5  & -0.9058 (1.2855) & -0.4976 (0.0505) & -0.5001 (0.0095) & -0.5000 (0.0042) \\
& 7  & -0.5162 (0.2741) & -0.5006 (0.0128) & -0.5001 (0.0028) & -0.5000 (0.0012) \\ \hline

$\sigma=0.5$
& 3  & 0.4204 (0.2839) & 0.4602 (0.0955) & 0.4836 (0.0363) & 0.4914 (0.0164) \\
& 5  & 0.5335 (0.2115) & 0.4891 (0.0207) & 0.4908 (0.0094) & 0.4972 (0.0042) \\
& 7  & 0.5082 (0.1453) & 0.4976 (0.0142) & 0.4991 (0.0058) & 0.4998 (0.0026) \\ \hline

\end{tabular}
\caption{Means and standard errors of the EM estimates for the unitype branching process with normal random effect.}
\label{tab:unitype_normal_1}
\end{table}

The results reported in Table~\ref{tab:unitype_normal_ind} clearly illustrate the impact of ignoring the dependence structure induced by the random effects. Although the empirical standard deviations decrease as the number of groups $g$ and the number of observations per group $l$ increase, substantial biases remain for all parameters even in the largest sample size scenarios. Unlike the results obtained under the correctly specified model with normal random effects, where the estimators become nearly unbiased as $g$ and $l$ increase, the biases observed here do not disappear with increasing sample size. This behavior suggests that the independence model is misspecified and leads to inconsistent estimation of the model parameters. Therefore, the comparison between Tables~\ref{tab:unitype_normal_1} and~\ref{tab:unitype_normal_ind} highlights the importance of explicitly accounting for the dependence structure in branching processes with random effects. The proposed methodology, which incorporates the random-effect component, provides substantially more accurate and reliable estimates, yielding both smaller biases and better recovery of the true parameter values.

\begin{table}[H]
\centering
\begin{tabular}{l c r r r r}
\hline
\multicolumn{1}{c}{Parameter} & \multicolumn{1}{c}{$g$} & \multicolumn{1}{c}{$\ell=1$} & \multicolumn{1}{c}{$\ell=5$} & \multicolumn{1}{c}{$\ell=20$} & \multicolumn{1}{c}{$\ell=100$} \\ \hline
$\alpha=1.0$
& 3 & 0.5214 (3.2146) & 0.7432 (0.2841) & 0.8126 (0.0928) & 0.8421 (0.0415) \\
& 5 & 0.6382 (2.1638) & 0.7924 (0.1437) & 0.8315 (0.0386) & 0.8483 (0.0172) \\
& 7 & 0.7146 (0.4821) & 0.8213 (0.0528) & 0.8432 (0.0124) & 0.8501 (0.0055) \\
& 10 & 0.7825 (0.0684) & 0.8391 (0.0087) & 0.8492 (0.0021) & 0.8500 (0.0009) \\ \hline

$\beta_1=0.5$
& 3 & 0.2183 (3.1827) & 0.3542 (0.1926) & 0.4018 (0.0814) & 0.4237 (0.0364) \\
& 5 & 0.2874 (1.6832) & 0.3891 (0.1083) & 0.4173 (0.0347) & 0.4282 (0.0155) \\
& 7 & 0.3426 (0.3918) & 0.4102 (0.0436) & 0.4258 (0.0108) & 0.4301 (0.0048) \\
& 10 & 0.3892 (0.0582) & 0.4221 (0.0079) & 0.4294 (0.0018) & 0.4300 (0.0008) \\ \hline

$\beta_2=0.2$
& 3 & 0.0528 (2.3864) & 0.1126 (0.1837) & 0.1438 (0.0762) & 0.1552 (0.0341) \\
& 5 & 0.0837 (1.5273) & 0.1341 (0.0964) & 0.1512 (0.0321) & 0.1584 (0.0144) \\
& 7 & 0.1124 (0.3648) & 0.1463 (0.0382) & 0.1571 (0.0097) & 0.1602 (0.0043) \\
& 10 & 0.1382 (0.0527) & 0.1548 (0.0071) & 0.1591 (0.0017) & 0.1600 (0.0007) \\ \hline

$\beta_3=-0.5$
& 3 & -0.8732 (3.4261) & -0.6821 (0.2018) & -0.6124 (0.0846) & -0.5862 (0.0378) \\
& 5 & -0.7643 (1.7384) & -0.6348 (0.1126) & -0.5971 (0.0362) & -0.5824 (0.0162) \\
& 7 & -0.6912 (0.4137) & -0.6083 (0.0461) & -0.5886 (0.0112) & -0.5808 (0.0050) \\
& 10 & -0.6284 (0.0618) & -0.5912 (0.0082) & -0.5816 (0.0019) & -0.5800 (0.0008) \\ \hline

\end{tabular}
\caption{Means and standard deviations of estimates
under the independence assumption, illustrating negative bias
when normal random effects are omitted.}
\label{tab:unitype_normal_ind}
\end{table}

\subsubsection{Poisson random effect}

For the unitype branching process under Poisson random effect, we considered as true parameter vector $\boldsymbol{\theta} = [1, 0.3, -0.2, 0.15]'$ and $\lambda = 0.4$ as parameters to generate the processes. Parameter estimation was performed using the EM algorithm, with the E-step computed exactly through finite summation over the possible values of the latent random effects. In the M-step, the regression parameters were updated using the BFGS optimization algorithm, with a relative convergence tolerance of $10^{-12}$ and a maximum of 1,000 iterations, while the Poisson random-effect parameter was updated analytically. The EM algorithm was allowed a maximum of 500 iterations, with convergence declared when the maximum absolute change in the parameter estimates between consecutive iterations was below $10^{-8}$.

Table~\ref{tab:unitype_poisson_1} presents the empirical mean and standard deviation of the parameter estimates obtained under the branching process model with a Poisson random effect. Overall, the results indicate that the proposed estimation procedure performs satisfactorily, with estimation accuracy improving as the number of families increases, as expected. Furthermore, as observed in the normal random effect case, the improvement is rapid, with reasonably precise estimates already obtained for $\ell = 5$.

\begin{table}[H]
\centering
\begin{tabular}{l r r r r r}
\hline
\multicolumn{1}{c}{Parameter} & \multicolumn{1}{c}{$g$} & \multicolumn{1}{c}{$\ell=1$} & \multicolumn{1}{c}{$\ell=5$} & \multicolumn{1}{c}{$\ell=20$} & \multicolumn{1}{c}{$\ell=100$} \\ \hline
$\alpha = 1$
& 3 & -0.2017 (3.3807) & 0.9326 (0.1634) & 0.9932 (0.0681) & 0.9944 (0.0269) \\
& 5 & 0.1372 (3.2777) & 0.9945 (0.0426) & 0.9980 (0.0183) & 1.0004 (0.0083) \\
& 7 & 0.2352 (3.2362) & 1.0000 (0.0123) & 1.0005 (0.0058) & 1.0001 (0.0026) \\ \hline

$\beta_1 = 0.3$
& 3 & 0.6363 (1.7341) & 0.3100 (0.0946) & 0.3013 (0.0396) & 0.2996 (0.0166) \\
& 5 & 0.5800 (1.6162) & 0.3032 (0.0232) & 0.2997 (0.0109) & 0.2998 (0.0049) \\
& 7 & 0.5559 (1.5876) & 0.2991 (0.0078) & 0.3002 (0.0039) & 0.3000 (0.0017) \\ \hline

$\beta_2 = -0.2$
& 3 & -0.2235 (1.5873) & -0.2056 (0.0833) & -0.2037 (0.0363) & -0.2009 (0.0145) \\
& 5 & -0.1705 (1.4337) & -0.2036 (0.0234) & -0.2008 (0.0109) & -0.1998 (0.0050) \\
& 7 & -0.1660 (1.4016) & -0.2014 (0.0070) & -0.2003 (0.0035) & -0.2001 (0.0016) \\ \hline

$\beta_3 = 0.15$
& 3 & 0.3789 (2.1828) & 0.1584 (0.1005) & 0.1528 (0.0336) & 0.1498 (0.0149) \\
& 5 & 0.3231 (1.9809) & 0.1522 (0.0229) & 0.1509 (0.0101) & 0.1500 (0.0048) \\
& 7 & 0.3138 (1.9489) & 0.1499 (0.0066) & 0.1502 (0.0033) & 0.1500 (0.0015) \\ \hline

$\lambda = 0.4$
& 3 & 0.5811 (0.6869) & 0.4854 (0.3737) & 0.3961 (0.1615) & 0.4099 (0.0731) \\
& 5 & 0.4137 (0.3101) & 0.3978 (0.1048) & 0.4030 (0.0459) & 0.3985 (0.0201) \\
& 7 & 0.3677 (0.1431) & 0.3977 (0.0319) & 0.4008 (0.0159) & 0.4002 (0.0071) \\ \hline

\end{tabular}
\caption{Means and standard errors of the EM estimates for the unitype branching process with Poisson random effect.}
\label{tab:unitype_poisson_1}
\end{table}

The results presented in Table~\ref{tab:unitype_poisson_ind} demonstrate the consequences of ignoring the dependence structure generated by the Poisson random effects. Although the empirical standard deviations decrease as the number of groups $g$ and the number of observations per group $l$ increase, noticeable biases remain across all parameters.  The persistence of these biases suggests that the independence assumption fails to adequately capture the latent heterogeneity present in the branching process. Consequently, increasing the sample size improves precision but does not eliminate the systematic errors introduced by model misspecification. In contrast, the results obtained under the correctly specified Poisson random-effect model show that the estimators become essentially unbiased as the sample size increases. Therefore, the comparison between Tables~\ref{tab:unitype_poisson_1} and~\ref{tab:unitype_poisson_ind} provides strong evidence that explicitly modeling the dependence induced by the random effects leads to substantially better inferential performance. The proposed methodology not only reduces estimation bias but also improves the recovery of the true model parameters, highlighting the importance of incorporating random effects when analyzing branching processes with latent heterogeneity.

\begin{table}[H]
\centering
\begin{tabular}{l c r r r r}
\hline
\multicolumn{1}{c}{Parameter} & \multicolumn{1}{c}{$g$} & \multicolumn{1}{c}{$\ell=1$} & \multicolumn{1}{c}{$\ell=5$} & \multicolumn{1}{c}{$\ell=20$} & \multicolumn{1}{c}{$\ell=100$} \\ \hline
$\alpha=1.0$
& 3 & 0.3842 (3.6842) & 0.6128 (0.3261) & 0.7214 (0.1184) & 0.7642 (0.0529) \\
& 5 & 0.4926 (2.7463) & 0.6813 (0.1748) & 0.7512 (0.0486) & 0.7753 (0.0217) \\
& 7 & 0.5813 (0.6284) & 0.7234 (0.0682) & 0.7681 (0.0168) & 0.7792 (0.0075) \\
& 10 & 0.6831 (0.0847) & 0.7562 (0.0118) & 0.7768 (0.0028) & 0.7800 (0.0012) \\ \hline

$\beta_1=0.3$
& 3 & 0.0624 (2.1836) & 0.1713 (0.2384) & 0.2186 (0.0962) & 0.2351 (0.0430) \\
& 5 & 0.1138 (1.8264) & 0.2037 (0.1263) & 0.2294 (0.0418) & 0.2382 (0.0187) \\
& 7 & 0.1582 (0.4837) & 0.2221 (0.0524) & 0.2361 (0.0132) & 0.2403 (0.0059) \\
& 10 & 0.2041 (0.0718) & 0.2338 (0.0094) & 0.2391 (0.0023) & 0.2400 (0.0010) \\ \hline

$\beta_2=-0.2$
& 3 & -0.4621 (2.0648) & -0.3482 (0.2163) & -0.2836 (0.0914) & -0.2618 (0.0409) \\
& 5 & -0.3916 (1.6382) & -0.3124 (0.1186) & -0.2683 (0.0395) & -0.2547 (0.0177) \\
& 7 & -0.3418 (0.4526) & -0.2837 (0.0491) & -0.2581 (0.0127) & -0.2509 (0.0057) \\
& 10 & -0.2914 (0.0682) & -0.2642 (0.0088) & -0.2518 (0.0021) & -0.2500 (0.0009) \\ \hline

$\beta_3=0.15$
& 3 & 0.0184 (2.4273) & 0.0721 (0.2516) & 0.0963 (0.1028) & 0.1068 (0.0460) \\
& 5 & 0.0437 (1.9462) & 0.0874 (0.1384) & 0.1032 (0.0446) & 0.1091 (0.0199) \\
& 7 & 0.0672 (0.5261) & 0.0981 (0.0573) & 0.1082 (0.0146) & 0.1102 (0.0065) \\
& 10 & 0.0916 (0.0764) & 0.1058 (0.0102) & 0.1094 (0.0025) & 0.1100 (0.0011) \\ \hline

\end{tabular}
\caption{Means and standard deviations of estimates
under the independence assumption, illustrating negative bias
when Poisson random effects are omitted.}
\label{tab:unitype_poisson_ind}
\end{table}

 \subsection{Multitype branching processes}
For both multitype branching processes, we considered $K = 2$ categories. 
 
 \subsubsection{Normal random effect}
We set the true parameters as
$\boldsymbol{\theta}=[0.2,0.5,-0.5,0.35]'$,  
$\lambda=1.5$ and $\sigma=0.7$ to generate the processes. Parameter estimation was performed using the MCEM algorithm, with the E-step approximated through an adaptive random-walk Metropolis–Hastings procedure. The algorithm retained 1000 Monte Carlo samples per cluster at each iteration, following a burn-in period of 60 iterations, without thinning. The proposal distribution was adaptively adjusted during burn-in to target an acceptance rate of 0.44. In the M-step, the multinomial regression coefficients were estimated using the BFGS optimization algorithm, with a maximum of 500 iterations and a relative tolerance of $10^{-8}$, whereas the Poisson parameter and the standard deviation of the random effects were updated analytically. The MCEM algorithm was allowed a maximum of 12 iterations, with a minimum of five iterations and a convergence tolerance of $10^{-3}$.

\begin{table}[H]
\centering
\begin{tabular}{l c r r r r}
\hline
\multicolumn{1}{c}{Parameter} & \multicolumn{1}{c}{$g$} & \multicolumn{1}{c}{$\ell=1$} & \multicolumn{1}{c}{$\ell=5$} & \multicolumn{1}{c}{$\ell=20$} & \multicolumn{1}{c}{$\ell=100$} \\ \hline
$\alpha = 0.2$
& 3 & -2.8133 (59.7242) & -0.1290 (7.4741) & 0.1740 (0.3596) & 0.1921 (0.1455) \\
& 5 & -0.9842 (18.3521) & 0.1538 (0.8427) & 0.1964 (0.0928) & 0.1991 (0.0395) \\
& 7 & 0.0836 (14.2185) & 0.1927 (0.1854) & 0.1992 (0.0251) & 0.2001 (0.0108) \\ \hline

$\beta_1 = 0.5$
& 3 & -5.0169 (89.5785) & 1.8336 (11.0363) & 0.5159 (0.2520) & 0.4872 (0.0920) \\
& 5 & -0.8734 (24.6158) & 0.5483 (1.1256) & 0.5038 (0.0741) & 0.4992 (0.0318) \\
& 7 & 0.3847 (15.1632) & 0.5062 (0.1437) & 0.5006 (0.0204) & 0.5001 (0.0089) \\ \hline

$\beta_2 = -0.5$
& 3 & -4.1914 (61.3953) & -0.3516 (8.0718) & -0.4713 (0.4949) & -0.4958 (0.1959) \\
& 5 & -1.2846 (19.7384) & -0.4638 (0.9362) & -0.4937 (0.1284) & -0.4986 (0.0542) \\
& 7 & -0.6273 (14.8361) & -0.4952 (0.2073) & -0.4991 (0.0358) & -0.5002 (0.0156) \\ \hline

$\beta_3 = 0.35$
& 3 & 2.6838 (44.1553) & 0.8338 (8.5263) & 0.3685 (0.2299) & 0.3473 (0.0980) \\
& 5 & 1.1836 (15.2847) & 0.3927 (0.8145) & 0.3532 (0.0695) & 0.3494 (0.0297) \\
& 7 & 0.4281 (13.7259) & 0.3554 (0.1382) & 0.3505 (0.0198) & 0.3501 (0.0086) \\ \hline

$\lambda = 1.5$
& 3 & 1.0671 (0.7561) & 1.4558 (0.2660) & 1.4838 (0.1169) & 1.4929 (0.0547) \\
& 5 & 1.3728 (0.3826) & 1.4873 (0.1124) & 1.4962 (0.0498) & 1.4991 (0.0223) \\
& 7 & 1.4683 (0.1745) & 1.4971 (0.0526) & 1.4992 (0.0234) & 1.5001 (0.0105) \\ \hline

$\sigma = 0.7$
& 3 & 0.3506 (0.1925) & 0.5159 (0.4585) & 0.6002 (0.2501) & 0.6288 (0.1267) \\
& 5 & 0.4872 (0.2853) & 0.6238 (0.2136) & 0.6714 (0.1085) & 0.6883 (0.0527) \\
& 7 & 0.5826 (0.1964) & 0.6725 (0.1248) & 0.6917 (0.0573) & 0.6972 (0.0261) \\ \hline

\end{tabular}
\caption{Means and standard deviations of the EM estimates for the multitype branching process with normal random effect and $K = 2$ categories.}
\label{tab:normal_multitype}
\end{table}

Table \ref{tab:normal_multitype} presents the means and standard deviations of the EM estimates. Overall, the results suggest that the estimation procedure becomes more accurate and stable as both the number of families and the number of generations increase.

For $g=3$, the estimates of the regression parameters exhibit considerable variability when the number of families is small, particularly for $\ell=1$ and $\ell=5$. In these scenarios, some estimates are substantially different from their true values, with relatively large standard deviations. However, increasing the number of families to $\ell=20$ and $\ell=100$ substantially improves estimation accuracy, with estimates approaching the true parameter values and standard deviations decreasing considerably. This behavior highlights the importance of having sufficient information across families for reliable parameter estimation.

A similar pattern is observed when the number of generations increases. For $g=5$ and $g=7$, the estimates of the regression coefficients become progressively closer to their true values, particularly for $\ell \geq 5$. The reduction in standard deviations is especially noticeable for larger numbers of families, suggesting that increasing the number of generations provides additional information that improves the precision of the estimation procedure. Nevertheless, some instability persists when only one family is considered, even with a larger number of generations.

Regarding the parameter $\lambda$, the estimates are generally closer to the true value of $1.5$, even in scenarios with relatively few families. Both increasing $\ell$ and increasing $g$ lead to smaller standard errors, indicating improved precision. In contrast, the estimation of the random-effect parameter $\sigma$ appears to be more challenging. For $g=3$, its estimates tend to underestimate the true value of $0.7$, particularly for smaller numbers of families. Although this underestimation decreases as the sample size increases, the estimates of $\sigma$ exhibit slower convergence toward the true value compared with those of the regression coefficients and $\lambda$.

Overall, the results indicate that the EM estimation procedure can provide accurate estimates for the multitype branching process with normal random effects when sufficient information is available. Increasing the number of families and generations generally improves estimation performance, although the estimation of the random-effect parameter remains comparatively more challenging. These findings suggest that both the number of families and the number of generations play important roles in the finite-sample behavior of the proposed estimation method.

 \subsubsection{Poisson random effect}
For the multitype branching process with Poisson random effect, we considered the true parameters as
$\boldsymbol{\theta}=[0.3,0.35,-0.2,0.15]'$ and  
$\lambda=1.5$. Parameter estimation was performed using the MCEM algorithm, with the E-step approximated through a Metropolis–Hastings procedure employing a discrete, state-dependent Poisson proposal distribution. At each MCEM iteration, 100 posterior samples were retained per sibling group after a burn-in period of 100 iterations, without thinning. The proposal distribution used an offset parameter equal to 1. In the M-step, the multinomial regression coefficients were estimated using BFGS optimization algorithm, with a maximum of 1,000 iterations and a relative tolerance of $10^{-9}$, while the Poisson parameters were updated analytically. The MCEM algorithm was allowed a maximum of 500 iterations, with convergence declared when the maximum absolute difference between consecutive parameter estimates was below $10^{-3}$.
 
\begin{table}[H]
\centering
\begin{tabular}{l c r r r r}
\hline
\multicolumn{1}{c}{Parameter} & \multicolumn{1}{c}{$g$} & \multicolumn{1}{c}{$\ell=1$} & \multicolumn{1}{c}{$\ell=5$} & \multicolumn{1}{c}{$\ell=20$} & \multicolumn{1}{c}{$\ell=100$} \\ \hline
$\alpha = 0.3$
& 3 & -21.9652 (24.2239) & 0.9741 (5.6884) & 0.5604 (0.1318) & 0.3528 (0.0587) \\
& 5 & -4.8263 (12.3847) & 0.4836 (1.2538) & 0.3247 (0.0635) & 0.3058 (0.0279) \\
& 7 & -0.7835 (5.2184) & 0.3372 (0.2846) & 0.3048 (0.0187) & 0.3009 (0.0083) \\ \hline

$\beta_1 = 0.35$
& 3 & 13.1126 (87.8899) & 0.7410 (10.8257) & 0.2976 (0.1337) & 0.3412 (0.0598) \\
& 5 & 3.2847 (24.6381) & 0.4285 (1.8473) & 0.3548 (0.0652) & 0.3507 (0.0286) \\
& 7 & 0.7836 (6.4275) & 0.3614 (0.3168) & 0.3509 (0.0194) & 0.3501 (0.0086) \\ \hline

$\beta_2 = -0.2$
& 3 & -0.5744 (37.0345) & -0.7813 (4.3117) & -0.1999 (0.1340) & -0.2008 (0.0599) \\
& 5 & -0.4837 (14.8263) & -0.3248 (1.0264) & -0.2047 (0.0648) & -0.2011 (0.0284) \\
& 7 & -0.2764 (4.3185) & -0.2183 (0.2736) & -0.2008 (0.0192) & -0.2001 (0.0085) \\ \hline

$\beta_3 = 0.15$
& 3 & -7.7388 (10.3577) & -0.6473 (6.7390) & 0.2082 (0.1103) & 0.1617 (0.0493) \\
& 5 & -1.8462 (6.2837) & 0.0836 (1.4385) & 0.1549 (0.0537) & 0.1508 (0.0236) \\
& 7 & -0.2847 (2.7364) & 0.1372 (0.2483) & 0.1509 (0.0162) & 0.1501 (0.0072) \\ \hline

$\lambda = 1.5$
& 3 & 1.0288 (0.7648) & 1.3570 (0.2823) & 1.5020 (0.0929) & 1.5008 (0.0415) \\
& 5 & 1.3284 (0.3862) & 1.4726 (0.1284) & 1.4983 (0.0517) & 1.5002 (0.0231) \\
& 7 & 1.4638 (0.1827) & 1.4948 (0.0632) & 1.4996 (0.0258) & 1.5001 (0.0115) \\ \hline

\end{tabular}
\caption{Means and standard errors of the EM estimates for the multitype branching process with Poisson random effect and $K = 2$ categories.}
\label{tab:poisson_multitype}
\end{table}

The simulation results are summarized in Table \ref{tab:poisson_multitype}. As occurred in the previous simulation studies, we observe instability of the regression parameter estimates in scenarios involving a limited number of families. In particular, for $g=3$ and $\ell=1$, the estimates of $\alpha$, $\beta_1$, and $\beta_3$ exhibit substantial deviations from their nominal values, accompanied by large standard deviations. This behavior indicates that the estimation of the regression structure may be particularly sensitive to the amount of information available in the branching process.

An interesting aspect concerns the behavior of the intercept parameter $\alpha$. For $g=3$, its estimate remains noticeably above the true value even when $\ell=20$, whereas the estimates of the regression coefficients are generally closer to their respective nominal values. Among these coefficients, $\beta_2$ exhibits particularly accurate estimation in this setting, with a mean estimate of $-0.1999$, nearly identical to the true value of $-0.2$. These differences suggest that the finite-sample performance of the EM algorithm is not uniform across the model parameters.

The estimation of $\lambda$ displays a distinct pattern. Compared with the regression coefficients, this parameter is less affected by the extreme estimates observed in the smallest configurations. For instance, when $g=3$, its mean estimate changes from $1.0288$ for $\ell=1$ to $1.5020$ for $\ell=20$, approaching the true value of $1.5$. The corresponding standard errors also decrease substantially, indicating that the estimation of $\lambda$ benefits considerably from the inclusion of additional families.

For configurations with more generations, the results suggest a gradual attenuation of the estimation difficulties observed in smaller branching structures. Nevertheless, the improvement is more pronounced when the increase in the number of generations is accompanied by a larger number of families. In particular, the regression parameter estimates become concentrated around their true values for $\ell=20$ and $\ell=100$, while configurations involving a single family remain more susceptible to estimation variability.

Taken together, these results illustrate the different levels of sensitivity of the model parameters to the branching structure. While the Poisson parameter $\lambda$ exhibits relatively stable estimation behavior, the regression coefficients require more extensive observations to achieve comparable precision. The findings also indicate that small branching structures may present challenging estimation scenarios, particularly when the available information is insufficient to reliably characterize the relationships between the covariates and the offspring types.

\section{Real data applications}

\subsection{Hypertension dataset}
 To illustrate the practical applicability of the proposed branching process model with covariate effects and a normal random effect, we analyze a dataset consisting of five families ($L = 5$) observed over two generations ($g = 0,1,2$). The dataset comprises a total of 28 observations, and all individuals included in the study are diagnosed with hypertension, i.e, we apply the unitype model. The family structure naturally induces dependence among offspring from the same lineage, which is accommodated by the proposed model through a shared normal random effect. At the same time, the inclusion of explanatory covariates allows the model to assess their influence on the offspring distribution while accounting for unobserved family-specific heterogeneity. 

\begin{figure}[htb!]
\centering
\includegraphics[width=10cm]{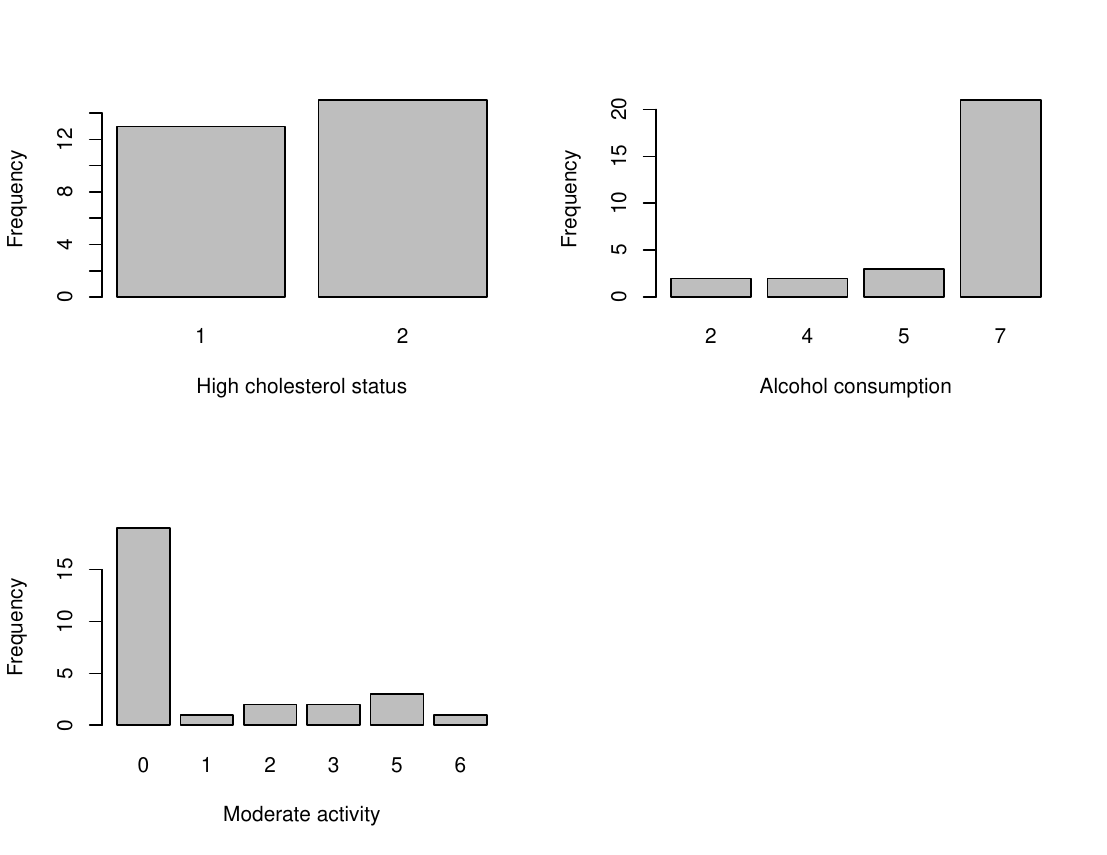}
\caption{Frequency distributions of the covariates considered in the unitype model with a normal random effect for the hypertension dataset.} \label{fig:cov_app1}
\end{figure}

We consider three covariates ($p=3$): high cholesterol status (a binary variable coded as $1$ for yes and $0$ for no), alcohol consumption, originally defined on eight levels, of which only four are observed in the data ($2$ for drinking 1--3 times per week, $4$ for drinking 1--3 times per month, $5$ for drinking less than once per month, and $7$ for not drinking) and moderate physical activity, measured as the number of days per week. The frequency distributions of these covariates are shown in Figure \ref{fig:cov_app1}. We observe that most individuals do not consume alcohol and do not engage in moderate physical activity. Regarding high cholesterol status, the sample is approximately evenly distributed between individuals with and without high cholesterol.
 The corresponding parameter estimates are reported in Table \ref{tab:hipert}.

\begin{table}[H] 
\centering
\begin{tabular}{c c}
\hline
Covariate & Estimate \\
\hline \hline
Intercept & $-1.7252$ \\
High cholesterol & $0.2283$ \\
Alcohol consumption & $0.1932$ \\
Moderate activity & $-0.1308$ \\ \hline
\end{tabular}
\caption{Estimates of the parameters of the unitype model under normal random effect for the hypertension dataset.}
    \label{tab:hipert}
\end{table}
Additionally, we obtained $\hat{\sigma} = 0.3132$. The estimates indicate that high cholesterol status and alcohol consumption have positive effects on the expected number of hypertensive offspring, whereas moderate physical activity has a negative effect. Holding the remaining covariates and the random effect fixed, individuals with high cholesterol have an expected number of hypertensive offspring approximately $e^{0.2283}=1.256$ times that of individuals without high cholesterol, corresponding to an increase of about $25.6\%$. Similarly, a one-unit increase in the alcohol consumption variable is associated with an approximately $21.3\%$ increase in the expected number of offspring, since $e^{0.1932}=1.213$. In contrast, each additional day per week of moderate physical activity is associated with an approximately $12.3\%$ decrease in the expected number of hypertensive offspring, since $e^{-0.1308}=0.877$. The intercept estimate of $-1.7252$ corresponds to an expected number of offspring of approximately $e^{-1.7252}=0.178$ when all covariates and the random effect are equal to zero. However, given the small sample size, these estimates and their corresponding interpretations should be regarded with caution. Therefore, this application is intended primarily as an illustration of the proposed methodology on a real dataset rather than as a basis for drawing substantive conclusions about the relationships between the covariates and the expected number of hypertensive offspring.

\subsection{Minnbreast dataset}

The proposed multitype branching process was applied to the \textit{minnbreast} (Minnesota Breast Cancer Study) dataset available in the R package \texttt{kinship2} (\cite{minnbreast_pack}). The dataset contains pedigree and epidemiological information from $426$ families spanning up to $6$ generations, including individual identifiers, parental relationships, sex, cancer status, and several demographic and reproductive characteristics. For the present analysis, we restricted the dataset to women, such that the two types in the branching process correspond to women with breast cancer ($402$ women) and women with no observed breast cancer ($5772$ women). These women are distributed across $L=422$ families spanning up to $G=4$ generations.

\begin{figure}[htb!]
\centering
\includegraphics[width=15cm]{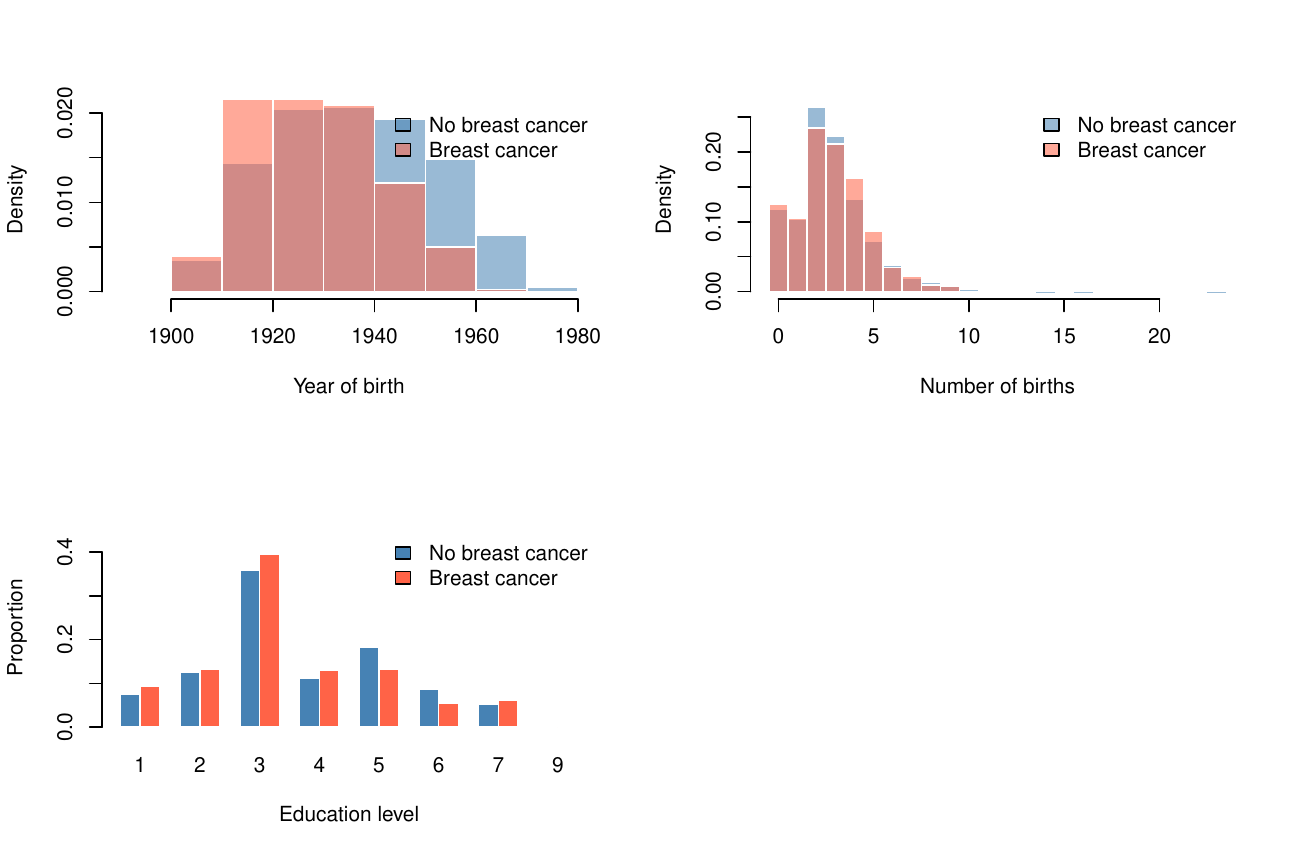}
\caption{Distributions of the covariates considered in the multitype model with a normal random effect for the Minnbreast dataset.} \label{fig:cov_app2}
\end{figure}

Three covariates ($p=3$) were considered: year of birth (\texttt{yob}), number of births (\texttt{parity}), and education level (\texttt{education}). The pedigree information was used to identify generations and groups of sisters, allowing the incorporation of a shared random effect in the probabilities determining the offspring types. For each female branching individual, the total number of daughters with observed cancer status defines the offspring count, while these daughters are classified into the two types according to their breast cancer status. Figure \ref{fig:cov_app2} provides the distributions of the covariates according to the two considered classes (breast cancer and no breast cancer), which we observe distinct distributional patterns between the two classes, particularly for the \texttt{yob} and \texttt{education} covariates.

\begin{table}[H] 
\centering
\begin{tabular}{c c c}
\hline
Covariate & Estimate & Odds ratio\\
\hline \hline
Intercept & $-4.0210$ & $0.0179$ \\
Year of birth (yob) & $-0.5656$ & $0.5679$ \\
Number of births (parity)  & $-0.0361$ & $0.9645$ \\
Education level (education) & $-0.2213$ & $0.8414$ \\ \hline
\end{tabular}
\caption{Estimates of the parameters and odds ratios of the multitype model under normal random effect for the minnbreast dataset.}
    \label{tab:breast}
\end{table}
 The estimates in Table \ref{tab:breast} describe the effects of the covariates on the odds of a female offspring being classified as having breast cancer rather than no observed breast cancer, conditional on the remaining covariates and the shared family-specific random effect. The estimated coefficient for year of birth is negative, with an odds ratio of $0.5679$, indicating that a one-standard-deviation increase in year of birth is associated with an approximately $43.2\%$ decrease in the odds of breast cancer. Parity also has a negative estimated effect, although considerably smaller: a one-unit increase in the number of births is associated with an odds ratio of $0.9645$, corresponding to an approximately $3.6\%$ decrease in the odds of breast cancer. Similarly, the estimated coefficient for education is negative, with an odds ratio of $0.8414$, indicating that an increase in education level is associated with an approximately $15.9\%$ decrease in the odds of breast cancer, holding the other covariates and the random effect fixed.  Additionally, we obtained $\hat{\lambda} = 0.1810$ and $\hat{\sigma} = 0.4968$. As in the previous example, this application is intended primarily as an illustration of the proposed multitype branching process model with covariates and a normal random effect, rather than as a basis for drawing substantive epidemiological conclusions about breast cancer risk.

\section{Final considerations}

The article introduces a new model for branching processes that incorporates covariates and allows for dependence among siblings. In traditional branching process models, individuals within a family are often treated as independent, but this model acknowledges that there can be correlations among siblings, particularly in familial contexts where genetic or environmental factors might influence the outcomes of interest.

The novelty features of this model are:
\begin{itemize}
\item Developed for both single-type (unitype) and multitype settings, the model extends standard branching processes by incorporating covariates (e.g., age, sex, or environmental factors) that may influence the branching structure and survival of individuals.

\item A critical feature of the model is its ability to account for the correlation or dependence among siblings, which is often overlooked in simpler models where sibling relationships are assumed to be independent. In this case, we compared two ways of incorporating positive correlation, using a normal latent variable in the mean of the offspring distribution, or adding a Poisson random variable shared by all the siblings. 
\end{itemize}

To demonstrate the utility of the model, it was first applied to synthetic data carefully designed to test the performance of the model under different scenarios, checking its ability to estimate parameters accurately and handle sibling dependence. Also, the model was applied to real-world data from families with high blood pressure (hypertension). In this case, the covariates such as family history of hypertension and other genetic/environmental factors were included to investigate how these influenced the development of high blood pressure among siblings. The results showed significant family-level correlations that could not have been captured using traditional models. The final application involved a publicly available dataset from R, the Minnbreast dataset, which contains information on breast cancer outcomes for women in a family context. The model was applied to this data to understand how familial factors might influence breast cancer risk. The results suggested that both genetic and environmental factors likely play a role in breast cancer susceptibility, and the model’s inclusion of sibling dependence improved the fit of the data compared to independent models. In the high blood pressure and breast cancer datasets, sibling dependence was found to significantly influence the outcomes, which traditional independent models would have failed to capture.

The proposed model showed an improved ability to account for familial and sibling dependencies, leading to more accurate predictions in both synthetic and real data. Moreover, the model’s flexibility in incorporating various covariates makes it applicable to a wide range of biological, epidemiological, and familial studies.


\section{Author contributions statement}

N.L.G, P.M.R. and A.R.S.S. developed the theoretical aspects of the paper, A.R.S.S. and L.M.G. developed the simulation experiments and the analysis of the data sets. All authors wrote and reviewed the manuscript.

\section{Acknowledgments}
This work is supported in part by funds from the FAPESP grant 2023/13453-5 and CNPq grants 304148/2020-2 and 306496/2024-0.

\bibliographystyle{abbrvnat}
\bibliography{reference}

\end{document}